\documentclass[preprint,12pt,nonatbib]{elsarticle}
\usepackage[a4paper,margin=2.6cm]{geometry}
\usepackage{fontspec}
\usepackage[english]{babel}
\usepackage{csquotes}
\usepackage{microtype}
\usepackage{amsmath,amssymb}
\usepackage{graphicx}
\usepackage{placeins}
\usepackage{float}
\usepackage{booktabs}
\usepackage{array}
\usepackage{seqsplit}
\usepackage[backend=biber,style=authoryear,sorting=nyt,maxcitenames=2,mincitenames=1,maxbibnames=8,uniquelist=false,uniquename=false,dashed=false]{biblatex}
\DeclareDelimFormat{nameyeardelim}{\addcomma\space}
\DeclareFieldFormat{doi}{doi:\space\href{https://doi.org/#1}{\seqsplit{#1}}}
\renewbibmacro*{in:}{\ifentrytype{article}{}{\printtext{\bibstring{in}\intitlepunct}}}
\DeclareFieldFormat[article]{number}{\mkbibparens{#1}}
\DeclareFieldFormat[article]{pages}{#1}
\renewbibmacro*{volume+number+eid}{%
  \printfield{volume}%
  \setunit*{}%
  \printfield{number}%
  \setunit{\addcomma\space}%
  \printfield{eid}}
\AtEveryBibitem{\iffieldundef{doi}{}{\clearfield{url}}}
\usepackage[colorlinks=true,linkcolor=blue,citecolor=blue,urlcolor=blue]{hyperref}
\journal{NeuroImage}

\begin{document}
\begin{frontmatter}

\title{Inside the Sphere: The Role of Intracellular Structure\\
in Diffusion MRI Cell-Size Estimation}

\author[ugr,dasci,citic]{Erick J. Canales-Rodríguez}
\author[epfl]{Ekin Taskin}
\author[ugr,dasci,citic]{Juan Manuel Górriz}
\author[epfl,cibm,chuv]{Jean-Philippe Thiran}
\author[epfl]{Jonathan Rafael-Patiño}

\affiliation[ugr]{organization={Department of Signal Theory, Networking and Communications, University of Granada},city={Granada},country={Spain}}

\affiliation[dasci]{organization={Andalusian Research Institute in Data Science and Computational Intelligence (DaSCI), University of Granada},city={Granada},country={Spain}}

\affiliation[citic]{organization={Research Centre for Information and Communication Technologies (CITIC), University of Granada},city={Granada},country={Spain}}

\affiliation[epfl]{organization={Signal Processing Laboratory 5 (LTS5), École Polytechnique Fédérale de Lausanne (EPFL)},city={Lausanne},country={Switzerland}}

\affiliation[cibm]{organization={Computational Medical Imaging \& Machine Learning Section, Center for Biomedical Imaging (CIBM)},city={Lausanne},country={Switzerland}}

\affiliation[chuv]{organization={Department of Radiology, Centre Hospitalier Universitaire Vaudois (CHUV)},city={Lausanne},country={Switzerland}}

\begin{abstract}
Cells in gray matter and tumors contain nuclei and membrane-bounded organelles, yet diffusion MRI models for estimating cell size often assume that intracellular water diffuses within a homogeneous sphere without internal barriers. We assessed how neglecting these structures affects outer cell-radius estimates. Using spectral and finite-element methods, we simulated diffusion signals from homogeneous cells and cells with concentric or displaced nuclei and organelle-like inclusions. Two pulsed-gradient spin-echo (PGSE) acquisitions were considered: one with multiple b-values at a single diffusion time, and another with multiple diffusion times. All simulated signals were fitted with a homogeneous-sphere model, evaluated using the Gaussian phase approximation (GPA) or an accelerated numerical approximation to the Laplacian spectral solution, with diffusivity fixed or jointly estimated with radius. For nuclear and inclusion geometries examined at multiple diffusion times (outer radii $3$--$5\,\mu\mathrm m$), the relative root-mean-square error in radius ($\mathrm{RMSE}_R$) was generally below $5\%$. In larger cells ($7$--$9\,\mu\mathrm m$) examined at a single diffusion time, joint spectral fitting yielded errors approaching $40\%$ for low-permeability nuclear envelopes or impermeable organelle-like inclusions, even when the latter occupied only $4.7\%$ of cell volume. Increasing the respective permeability to $200\,\mu\mathrm m/\mathrm s$ reduced these errors to approximately $4\%$ in the corresponding $7\,\mu\mathrm m$ configurations. When diffusivity was fixed to its true value, GPA generally outperformed the spectral approximation under the single-diffusion-time acquisition. Nuclear displacement introduced only small additional errors. Thus, homogeneous-sphere models can remain reliable despite intracellular complexity, but accuracy depends on membrane permeability, acquisition, and fitting assumptions.
\end{abstract}

\end{frontmatter}

\section{Introduction}

Diffusion magnetic resonance imaging (dMRI) probes water motion over micrometre length scales, providing sensitivity to cellular architecture far below the spatial resolution of acquired images \parencite{Alexander2019Review}. Models that represent intracellular water diffusion within spherical compartments are widely used to estimate cell-body dimensions from dMRI signals. In grey matter, Soma and Neurite Density Imaging (SANDI) uses a spherical compartment to estimate apparent soma size \parencite{E07}; subsequent work has extended its application to clinical acquisitions \parencite{Schiavi2023ClinicalSANDI,P48}. In tumors, spherical intracellular compartments are used in VERDICT \parencite{P56}, IMPULSED \parencite{P31,P34,P08}, POMACE \parencite{P57}, and MRI-cytometry \parencite{P09}. Approaches that also account for water exchange across the cell membrane include INDIANA \parencite{E15}, the joint IMPULSED--exchange model \parencite{P14}, and Cellular Exchange Imaging (CEXI) \parencite{P43}. The broad use of spherical compartments motivates a closer examination of the assumptions that determine the accuracy of their cell-size estimates.

In the commonly used non-exchanging sphere model, intracellular water diffusion is restricted within a sphere of radius $R$, with a spatially uniform intrinsic water diffusivity $D$ and a reflecting outer boundary. The dMRI signal from this compartment is often calculated using the Gaussian phase approximation (GPA) \parencite{Neuman1974,Balinov1993}. In tissue applications, the fitted radius is interpreted as an effective cell size characterizing the distribution of cellular dimensions contributing to the dMRI signal \parencite{Olesen2022GrayMatter,P39}. This interpretation relies on two distinct approximations: that a sphere adequately represents the outer shape of the cell and that intracellular water can be treated as a single homogeneous diffusion compartment. Here, we focus on the second approximation and ask how accurately the outer cell radius is recovered when the dMRI signal is affected by intracellular barriers omitted from the fitted spherical model.

Cells contain a nucleus and other membrane-delimited structures immersed in cytoplasm, with potentially different water diffusivities and permeabilities across their interfaces. These structures partition the intracellular aqueous space and influence the trajectories of diffusing water. The effects of these structures on the dMRI signal can depend on compartment sizes and spatial arrangements, water diffusivities, membrane permeabilities, and diffusion-encoding gradient amplitudes and timings.

The influence of the cell nucleus on dMRI has been investigated using idealized cells with concentric nuclear and cytoplasmic compartments. Numerical studies have examined the effects of nuclear volume fraction, differences in nuclear and cytoplasmic diffusivities, membrane transport, and diffusion-encoding timescales on apparent diffusivity and dMRI contrast \parencite{P07,P27}. Related work has optimized acquisitions for sensitivity to nuclear dimensions \parencite{P01} and evaluated high-$b$-value dMRI signals with distinct nuclear and cytoplasmic transverse relaxation times \parencite{P37}.

Relatively few studies have investigated the influence of intracellular structures beyond the nucleus on dMRI. Experimental disruption of Golgi and cytoskeletal organization in cultured cells produced predominantly small or statistically nonsignificant changes in apparent diffusivity under the pulsed and oscillating gradient conditions tested \parencite{P25}. Very-high-gradient NMR experiments in yeast, interpreted using an organelle-inspired model, have suggested diffusion components associated with subcellular length scales \parencite{E16}.

Morphological measurements provide quantitative evidence of intracellular heterogeneity. Three-dimensional reconstructions of viable breast cancer cells reported a mean nucleus-to-cell centroid separation of approximately $1.4\,\mu\mathrm{m}$ and mitochondrial volume fractions averaging 6.7\% of total cell volume \parencite{Wen2017MCF7}. Electron microscopy of neuronal somata found mitochondrial volume fractions of approximately 5.5--7.1\% of the cytoplasmic volume excluding the nucleus \parencite{Wang2026SomaticMito}. These observations motivate the study of displaced nuclei and additional membrane-bounded inclusions.

Previous work has examined how acquisition conditions, noise, and contributions from other tissue compartments affect the sensitivity of dMRI to sphere radius \parencite{P38}. Here, we investigate how intracellular structures omitted from a homogeneous-sphere model without internal barriers alter estimates of the outer cell radius $R$ and, when fitted jointly, the homogeneous diffusivity $D$. To isolate the effects of intracellular structure, we compare four models with the same spherical outer boundary: a homogeneous aqueous sphere (M0), a cell with a concentric nucleus (M1), a cell with a displaced nucleus (M2), and a cell with a concentric nucleus and multiple idealized membrane-bounded aqueous inclusions (M3). M0 provides the homogeneous reference, while M2 and M3 extend M1 by introducing nuclear displacement and additional intracellular inclusions, respectively.

Reference intracellular dMRI signals are calculated using analytical spectral formulations for M0 and M1, and finite-element calculations for M2 and M3, for which comparable analytical spectral solutions are not available. Although these signals are generated from different intracellular geometries, cell radius is always estimated by fitting a homogeneous-sphere dMRI model, with intrinsic diffusivity either fixed or estimated jointly with radius. The analysis considers two application-motivated pulsed-gradient spin-echo (PGSE) acquisition settings, encompassing different cell-size and diffusion regimes relevant to grey matter and cellular imaging in tumors. Throughout, the comparison is based on the intracellular water signal.

Our numerical results identify conditions in which homogeneous-sphere models provide accurate cell-radius estimates and others in which intracellular structure introduces substantial errors. In selected configurations, low-permeability nuclear or organelle membranes produced radius errors approaching 40\%. More generally, the magnitude and, in some cases, the sign of the estimation errors depend on intracellular properties, acquisition conditions, and whether diffusivity is fixed or estimated jointly with radius. Measurement noise further affects the accuracy and variability of these estimates.

\section{Theory}

\subsection{Idealized intracellular geometries}
\label{sec:models}
\begin{figure}[t]
\centering
\includegraphics[width=\linewidth]{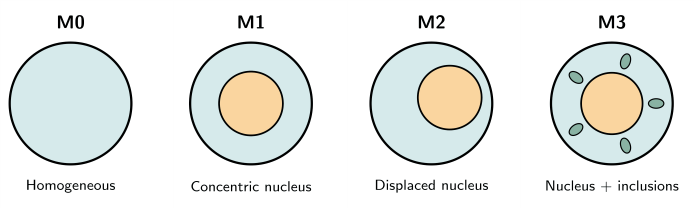}
\caption{Schematic cross-sections of the four idealized three-dimensional intracellular diffusion geometries: homogeneous aqueous sphere (M0), concentric nucleus (M1), displaced nucleus (M2), and concentric nucleus with multiple membrane-bounded aqueous inclusions (M3). All panels share a spherical reflecting outer boundary. Colors distinguish aqueous regions; outlines indicate interfaces, whose permeability is specified separately. Radii, inclusion counts, and positions are illustrative and not to scale.}
\label{fig:models}
\end{figure}

We represent an isolated cell as a spherical aqueous domain of radius $R_{\mathrm c}$, enclosed by an impermeable outer membrane. Figure~\ref{fig:models} schematically illustrates four intracellular geometries sharing this boundary. All regions represent water-filled compartments with uniform intrinsic diffusivities, and water exchange across internal membranes is governed by their permeabilities.

\textit{The homogeneous-sphere model (M0)} consists of a single aqueous compartment with uniform diffusivity. It provides the reference geometry and the simplified dMRI signal model used for radius estimation. \textit{M1 (concentric nucleus)} adds a spherical nuclear compartment with radius $R_{\mathrm n}$, nuclear diffusivity $D_{\mathrm n}$, cytoplasmic diffusivity $D_{\mathrm c}$, and nuclear-envelope permeability $\kappa_{\mathrm n}$. \textit{M2 (displaced nucleus)} retains the compartments and physical parameters of M1 but displaces the nucleus from the cell center, without changing the radii or allowing compartment boundaries to intersect. \textit{M3 (nucleus and organelle-like inclusions)} retains a concentric nucleus and adds multiple membrane-bounded aqueous inclusions within the cytoplasm. These inclusions provide simplified geometric representations of intracellular organelles; their number, geometry, diffusivities, and interface permeabilities are specified in Methods.

The models isolate different contributions of intracellular structure. M1 introduces a concentric nucleus relative to M0; M2 isolates nuclear displacement relative to M1; and M3 examines the influence of additional inclusions in cells with a concentric nucleus. In matched comparisons, $R_{\mathrm c}$ and all other unmodified physical parameters are held fixed. The corresponding numerical experiments are described in Methods.

\subsection{Diffusion dynamics and the PGSE signal}
We model intracellular water as a union of aqueous regions $\Omega=\bigcup_i\Omega_i$, each with a uniform local diffusion coefficient $D_i$. The transverse magnetization $m_i(\mathbf r,t)$ in each region evolves according to the Bloch--Torrey equation,

\begin{equation}
  \frac{\partial m_i(\mathbf r,t)}{\partial t}
  =D_i\nabla^2m_i(\mathbf r,t)-i\gamma\,G(t)(\mathbf g\cdot\mathbf r\,)m_i(\mathbf r,t),
  \qquad \mathbf r\in\Omega_i,
  \label{eq:bloch_torrey}
\end{equation}

where $\gamma$ is the gyromagnetic ratio and $G(t)$ is the magnitude of the applied time-dependent linear magnetic field gradient pointing along the unit vector $\mathbf g$, including the sign reversal associated with the refocusing pulse. Magnetization is initially uniform, $m_i(\mathbf r,0)=1$, and the outer cell membrane is impermeable. Across an internal membrane separating regions $i$ and $j$, flux conservation and a linear permeability law give

\begin{equation}
 D_i\partial_{\mathbf n}m_i
 =D_j\partial_{\mathbf n}m_j
 =\kappa_{ij}(m_j-m_i),
 \label{eq:interface}
\end{equation}

where the same normal $\mathbf n$ is directed from region $i$ to region $j$ in both derivatives. At $\kappa_{ij}=0$, the interface is impermeable, with a reflecting condition on each side. In the limit $\kappa_{ij}\to\infty$, magnetization and diffusive flux are continuous across the interface. We assume identical equilibrium water densities and relaxation weighting in all regions \parencite{P44,P47}.

For rectangular PGSE encoding, the magnitude of the applied time-dependent gradient takes the form

\begin{equation}
G(t)=
\begin{cases}
G, & 0\le t\le\delta,\\
0, & \delta<t<\Delta,\\
-G, & \Delta\le t\le\Delta+\delta.
\end{cases}
\label{eq:pgse_gradient}
\end{equation}

Here $\delta$ is the gradient-pulse duration and $\Delta$ the separation between pulse onsets. We define $q=\gamma G\delta$ and $b=q^2(\Delta-\delta/3)$. The normalized intracellular dMRI signal is the volume-averaged transverse magnetization at the end of the encoding,

\begin{equation}
 E(\mathbf g;G,\delta,\Delta)
 =\frac{1}{V}\sum_i\int_{\Omega_i}
 m_i(\mathbf r,\Delta+\delta)\,d\mathbf r,
 \qquad V=\sum_i|\Omega_i|.
 \label{eq:volume_signal}
\end{equation}

\subsection{Homogeneous-sphere Gaussian phase approximation}
Under GPA, the phase accumulated during diffusion encoding is treated as Gaussian, so that signal attenuation is determined by its second cumulant. For a reflecting sphere of radius $R$ and intrinsic diffusivity $D$, the finite-PGSE signal is $E_{\mathrm{GPA}}=\exp[-bD_{\mathrm{app}}^{\mathrm{GPA}}]$. Introducing the characteristic diffusion time $t_c=R^2/D$, the apparent diffusivity is given by \parencite{Neuman1974,Balinov1993}

\begin{equation}
\begin{aligned}
D_{\mathrm{app}}^{\mathrm{GPA}}(R,D;\delta,\Delta)
&=\frac{2D t_c^3}{\delta^2(\Delta-\delta/3)}
\sum_{n=1}^{\infty}\frac{1}{\alpha_{1n}^6(\alpha_{1n}^2-2)}
\Bigg[\frac{2\alpha_{1n}^2\delta}{t_c}
-2\left(1-e^{-\alpha_{1n}^2\delta/t_c}\right)\\[-1mm]
&\hspace{2em}
-e^{-\alpha_{1n}^2(\Delta-\delta)/t_c}
\left(1-e^{-\alpha_{1n}^2\delta/t_c}\right)^2\Bigg].
\end{aligned}
\label{eq:gpa_apparent_diffusivity}
\end{equation}

The dimensionless $\alpha_{1n}$ ($n\geq1$) are the positive roots of $j_1'(\alpha_{1n})=0$, where $j_1$ is the spherical Bessel function of order one. This is equivalent to the conventional condition $J_{3/2}(\alpha_{1n})/\alpha_{1n}=J_{5/2}(\alpha_{1n})$ employed in the SANDI formulation \parencite{E07}.

When the $b$-value is varied only through gradient amplitude $G$, with $\delta$ and $\Delta$ fixed, the GPA signal depends on $(R,D)$ through the single quantity $D_{\mathrm{app}}^{\mathrm{GPA}}$. Thus $R$ and $D$ cannot be identified independently from such data, and $D$ must be fixed or constrained by additional information. Varying the encoding timings can provide independent sensitivity to both parameters. This limitation is specific to the GPA representation and need not hold for more general models, such as the spectral formulation introduced below.

\subsection{Spectral formulation of the finite-PGSE signal}
The spectral Laplacian matrix formalism describes diffusion under finite gradient pulses by expanding the Bloch--Torrey solution in eigenfunctions of the diffusion operator \parencite{Callaghan1997,Grebenkov2008,Grebenkov2009}. This formalism accounts for restriction and water exchange across internal membranes without invoking GPA. Applications include planar, cylindrical, and spherical pores \parencite{CoddCallaghan1999}, multilayer structures with permeable interfaces \parencite{P44}, and diffusion confined to cylindrical surfaces \parencite{CanalesRodriguez2026CylSurface}. In the present study, the spatial eigenfunctions are obtained from analytical spherical and concentric multilayer solutions for M0 and M1 \parencite{Grebenkov2008,P44}, whereas for M2 and M3 they are approximated using finite-element methods \parencite{E09,P46,P47}.

For each intracellular geometry, the diffusion eigenfunctions have spatial components $\phi_k^{(i)}(\mathbf r)$ in the aqueous regions $\Omega_i$, where the diffusivities $D_i$ are uniform. Within each region, these components satisfy

\begin{equation}
 -D_i\nabla^2\phi_k^{(i)}(\mathbf r)
 =\lambda_k\phi_k^{(i)}(\mathbf r),
 \qquad \mathbf r\in\Omega_i.
 \label{eq:diffusion_modes}
\end{equation}

The reflecting outer boundary and the membrane conditions in Eq.~\eqref{eq:interface} define the global eigenfunctions, each with a common eigenvalue $\lambda_k$ across its components. The eigenfunctions are orthonormal over the total intracellular aqueous volume. For a gradient direction $\mathbf g$, define

\begin{equation}
\begin{aligned}
\Lambda_{kl}&=\lambda_k\delta_{kl},\\
X_{kl}&=\sum_i\int_{\Omega_i}\phi_k^{(i)}(\mathbf r)^*
(\mathbf g\cdot\mathbf r)\phi_l^{(i)}(\mathbf r)\,d\mathbf r,\\
v_k&=\frac{1}{\sqrt V}\sum_i\int_{\Omega_i}\phi_k^{(i)}(\mathbf r)^*\,d\mathbf r.
\end{aligned}
\label{eq:spectral_matrices}
\end{equation}

Here $\boldsymbol\Lambda$ contains the diffusion eigenvalues, $\mathbf X$ represents position along the applied gradient, and $\mathbf v$ gives the coefficients of the initially uniform magnetization. The factor $V^{-1/2}$ normalizes the signal to unity at zero diffusion weighting. For two rectangular gradient pulses, the dMRI signal is given by

\begin{equation}
\begin{aligned}
E_{\mathrm{spec}}&=\mathbf v^\dagger\mathbf P^\dagger\mathbf H\mathbf P\mathbf v,\\
\mathbf P&=\exp[-\delta\boldsymbol\Lambda-iq\mathbf X],\\
\mathbf H&=\exp[-(\Delta-\delta)\boldsymbol\Lambda].
\end{aligned}
\label{eq:spectral_pgse}
\end{equation}

Here the exponentials of matrices denote matrix exponentials, not elementwise exponentials, and $\dagger$ denotes the conjugate transpose. The operators $\mathbf P$ and $\mathbf P^\dagger$ describe diffusion and exchange during the first and second gradient pulses, respectively, with opposite effective gradient polarities; $\mathbf H$ describes diffusion and exchange during the intervening gradient-free interval. Equation~\eqref{eq:spectral_pgse} retains the full rectangular gradient-pulse durations and, within the assumed Bloch--Torrey diffusion model, does not invoke a phase or narrow-pulse approximation. It is exact in the complete eigenfunction basis. In practice, the expansion is truncated; for M2 and M3, the eigenfunctions are also approximated by finite elements. The numerical accuracy of these representations is examined in Methods.

\subsection{Analytical spectral representation for M0 and M1}

\textit{Homogeneous sphere (M0):} For M0, the spherical geometry and isotropic diffusion ensure axial symmetry about the applied gradient. Choosing this direction as the polar axis, the spatial eigenfunctions contributing to the signal can be represented using the axisymmetric spherical harmonics $Y_{\ell0}$. Writing $\rho=r/R_{\mathrm c}$, we express the normalized eigenfunctions as

\begin{equation}
\begin{aligned}
 &\phi_{\ell n}(r,\theta)
 =R_{\mathrm c}^{-3/2}u_{\ell n}^{(0)}(\rho)Y_{\ell0}(\theta),\\
 &u_{\ell n}^{(0)}(\rho)
 =c_{\ell n}j_\ell(\alpha_{\ell n}\rho),\\
 &\int_0^1\rho^2\bigl|u_{\ell n}^{(0)}(\rho)\bigr|^2\,d\rho=1.
\end{aligned}
\label{eq:m0_eigenfunctions}
\end{equation}

The positive roots $\alpha_{\ell n}$ ($n\geq1$) satisfy the reflecting-boundary condition $j_\ell'(\alpha_{\ell n})=0$. The constant mode has $\ell=n=0$ and $\alpha_{00}=0$. The diffusion eigenvalues are $\lambda_{\ell n}=D_{\mathrm c}\alpha_{\ell n}^2/R_{\mathrm c}^2$. The dimensionless diffusion and position matrices are given by

\begin{equation}
\begin{aligned}
 \widehat{\Lambda}^{(0)}_{\ell n,\ell'k}
 &=\delta_{\ell\ell'}\delta_{nk}\,\alpha_{\ell n}^{2},\\
 \widehat X^{(0)}_{\ell n,\ell+1,k}
 &=\frac{\ell+1}{\sqrt{(2\ell+1)(2\ell+3)}}
  \int_0^1\rho^3u_{\ell n}^{(0)}(\rho)
                   u_{\ell+1,k}^{(0)}(\rho)\,d\rho.
\end{aligned}
\label{eq:m0_matrices}
\end{equation}

These expressions are equivalent to the spherical spectral formulation reported previously in \parencite[Table~1]{Grebenkov2008}, but use a different representation. Specifically, we use normalized spherical harmonics instead of Legendre polynomials. The factor $R_{\mathrm c}^{-3/2}$ accounts for normalization over the physical sphere rather than the unit sphere, and the position-matrix elements are expressed as radial integrals.

The dimensional matrices in Eq.~\eqref{eq:spectral_matrices} follow as $\boldsymbol\Lambda=(D_{\mathrm c}/R_{\mathrm c}^2)\widehat{\boldsymbol\Lambda}$ and $\mathbf X=R_{\mathrm c}\widehat{\mathbf X}$. In this real basis, the position matrix is symmetric, and only modes with adjacent angular orders ($|\ell-\ell'|=1$) are coupled. In our implementation, the radial integrals defining $\widehat{\mathbf X}^{(0)}$ are evaluated numerically. For a chosen spectral truncation, both dimensionless matrices $\widehat{\boldsymbol\Lambda}^{(0)}$ and $\widehat{\mathbf X}^{(0)}$ are independent of $R_{\mathrm c}$ and $D_{\mathrm c}$ and can therefore be precomputed and reused for different cell radii, diffusivities and acquisition settings.

\textit{Concentric nucleus (M1):} The nucleus and cytoplasm have different radial eigenfunctions, coupled by the permeability and flux conditions at the spherical nuclear envelope. Angular dependence and the adjacent-order selection rule remain the same as for M0. The analytical multilayer framework supplies the piecewise radial solutions and their matching conditions \parencite{P44}. Their parameter dependence can be summarized using $\eta=R_{\mathrm n}/R_{\mathrm c}$, $\chi=D_{\mathrm n}/D_{\mathrm c}$, and $h=\kappa_{\mathrm n}R_{\mathrm c}/D_{\mathrm c}$:

\begin{equation}
\begin{aligned}
\boldsymbol\Lambda^{(1)}&=\frac{D_{\mathrm c}}{R_{\mathrm c}^2}
\widehat{\boldsymbol\Lambda}^{(1)}(\eta,\chi,h),\\
\mathbf X^{(1)}&=R_{\mathrm c}\widehat{\mathbf X}^{(1)}(\eta,\chi,h).
\end{aligned}
\label{eq:m1_matrices}
\end{equation}

At the nuclear envelope, the permeability condition in Eq.~\eqref{eq:interface} relates the diffusive flux to the magnetization difference between nucleus and cytoplasm. The radial eigenvalues and position-coupling integrals therefore depend on $(\eta,\chi,h)$. When $\kappa_{\mathrm n}=0$, the nuclear envelope is impermeable, and the nucleus and cytoplasm have independent diffusion modes. In the limit $\kappa_{\mathrm n}\to\infty$, magnetization and diffusive flux become continuous across the interface. If, in addition, $D_{\mathrm n}=D_{\mathrm c}$, M1 becomes equivalent to the homogeneous sphere M0. Root finding, radial integration and the treatment of impermeable interfaces are documented in the released code; numerical verification is summarized in Methods.

\subsection{Finite-element spectral representation for M2 and M3}
For M2 and M3, the spatial eigenfunctions are approximated using finite elements on tetrahedral meshes of the intracellular aqueous compartments. Within each compartment, the magnetization is represented by piecewise-linear functions. At permeable membranes, independent magnetization values are retained on the two sides of each interface, allowing discontinuities in magnetization. These values are coupled through the membrane permeability conditions, which determine the diffusive flux between adjacent compartments \parencite{E09,P46,P47}.

The resulting coupled eigenvalue problem provides numerical approximations to the eigenfunctions and eigenvalues of the diffusion operator. These are then used to construct the matrices $\boldsymbol\Lambda$ and $\mathbf X$, and the initial-state coefficients $\mathbf v$, introduced in Eq.~\eqref{eq:spectral_matrices}. For impermeable interfaces, the compartments have independent diffusion modes, whereas finite permeability couples their eigenfunctions through the interface conditions. The finite-element eigenvalue calculations were performed using the SpinDoctor framework \parencite{E09,P47}. This allowed the same Laplacian spectral formulation to be used for the analytical and finite-element geometries; mesh construction and numerical convergence tests are described in Methods.

\section{Materials and methods}

\subsection{Study design and comparison strategy}
We assessed how intracellular structure affects outer-cell-radius estimation by generating dMRI signals for the four geometries M0--M3 (Section~\ref{sec:models}) and fitting a homogeneous-sphere model (M0) to each signal. M0 establishes the estimation and signal-approximation errors in the absence of internal membranes; M1 quantifies the effect of a concentric nucleus. Paired comparisons with M1 then isolate the additional effects of nuclear displacement (M2) and aqueous intracellular inclusions (M3). We investigated these effects under two application-motivated acquisition settings and with either fixed or jointly estimated diffusivity.

\subsection{PGSE acquisition settings and application contexts}
We used two rectangular-PGSE acquisition settings (Table~\ref{tab:pgse}). P1 (SANDI Connectome 2.0) follows the five-shell, fixed-timing high-gradient acquisition developed for the high-performance Connectome 2.0 scanner \parencite{P48}, motivated by SANDI \parencite{E07}. P2 (POLAR--CEXI) uses eight optimized combinations of gradient amplitude and timing for cell-size estimation with a CEXI-type model \parencite{P54}, designed for the MAGNETOM Cima.X scanner. P1 uses fixed pulse timings ($\delta=6\,\mathrm{ms}$ and $\Delta=13\,\mathrm{ms}$), whereas P2 varies both timings and gradient amplitude.

For each acquisition setting, we simulated 256 diffusion-weighted magnitude measurements distributed among the encodings in Table~\ref{tab:pgse}, together with five $b=0$ measurements for P1 and eight for P2.

\begin{table}[t]
\centering
\caption{PGSE encoding settings for P1 (SANDI Connectome 2.0) and P2 (POLAR--CEXI). The $N$ column gives the number of independent synthetic magnitude measurements generated for each encoding. $G$ is in mT/m, $\delta$ and $\Delta$ in ms, and $b$ in s/mm$^2$. Each setting comprises 256 diffusion-weighted measurements.}
\label{tab:pgse}
\small
\setlength{\tabcolsep}{5pt}
\begin{tabular}{@{}ccrrrrr@{}}
\toprule
Protocol & Shell & $G$ & $\delta$ & $\Delta$ & $b$ & $N$ \\
\midrule
P1 & 1 & 168.011 & 6.0 & 13.0 & 800 & 32 \\
   & 2 & 230.058 & 6.0 & 13.0 & 1500 & 32 \\
   & 3 & 348.901 & 6.0 & 13.0 & 3450 & 64 \\
   & 4 & 409.392 & 6.0 & 13.0 & 4750 & 64 \\
   & 5 & 460.117 & 6.0 & 13.0 & 6000 & 64 \\
\addlinespace[3pt]
P2 & 1 & 27 & 10.2 & 34.5 & 168.814 & 32 \\
   & 2 & 154 & 5.1 & 8.5 & 300.200 & 32 \\
   & 3 & 36 & 19.6 & 32.5 & 925.237 & 32 \\
   & 4 & 38 & 23.4 & 29.5 & 1227.943 & 32 \\
   & 5 & 172 & 5.1 & 28.2 & 1459.361 & 32 \\
   & 6 & 141 & 11.0 & 14.2 & 1813.464 & 32 \\
   & 7 & 165 & 5.4 & 47.7 & 2607.881 & 32 \\
   & 8 & 79 & 20.7 & 30.7 & 4555.032 & 32 \\
\bottomrule
\end{tabular}
\end{table}

\subsection{Intracellular geometries and physical parameters}\label{sec:cell_params}
Table~\ref{tab:design} summarizes the parameters studied for each geometry, with P1 and P2 defining the acquisition settings. For M0, we examined cell radii $R_{\mathrm c}=3,5,7,9,11,13,15\,\mu\mathrm m$ and intrinsic diffusivities $D=0.6$ and $2\,\mu\mathrm m^2/\mathrm{ms}$ across the tested acquisition conditions. These homogeneous-sphere simulations establish the reference for the estimation experiments.

For M1, two application-motivated cellular regimes were examined. With P1, representative soma-scale configurations have $R_{\mathrm c}=7$ or $9\,\mu\mathrm m$, $R_{\mathrm n}/R_{\mathrm c}=0.6$, and $D_{\mathrm c}=2\,\mu\mathrm m^2/\mathrm{ms}$, consistent with the diffusivity adopted in SANDI-based applications \parencite{E07,P48}. With P2, the smaller-cell configurations have $R_{\mathrm c}=3$ or $5\,\mu\mathrm m$, $R_{\mathrm n}/R_{\mathrm c}=0.8$, and $D_{\mathrm c}=0.6\,\mu\mathrm m^2/\mathrm{ms}$. The selected radii are motivated by the small-cell dimensions examined in cellular diffusion studies \parencite{P43}, while the lower intrinsic diffusivity was chosen to investigate a slower-diffusion regime. The P2 acquisition follows the POLAR--CEXI design \parencite{P54}. The nuclear diffusivity ratios were $D_{\mathrm n}/D_{\mathrm c}=0.7,1,1.3$, and nuclear-envelope permeability was varied over $\kappa_{\mathrm n}=0,20,50,100,200,500,\infty\,\mu\mathrm m/\mathrm s$. The intermediate permeabilities explore a broad sensitivity range in the context of cellular water-exchange models \parencite{P43,Jelescu2022NEXI}; the largest finite value follows a previously used fast-exchange nuclear-envelope modelling assumption \parencite{P37}. The main permeability series used $D_{\mathrm n}=D_{\mathrm c}$. Additional diffusivity contrasts were examined with a fully transparent nuclear interface for both cell sizes under each acquisition, and at $\kappa_{\mathrm n}=200\,\mu\mathrm m/\mathrm s$ for $R_{\mathrm c}=7\,\mu\mathrm m$ with P1 and $R_{\mathrm c}=5\,\mu\mathrm m$ with P2.

For M2, the nucleus was displaced along a fixed axis by $d=\xi(R_{\mathrm c}-R_{\mathrm n})$, with $\xi=0,1/3,2/3$. The principal geometries are $(R_{\mathrm c},R_{\mathrm n})=(7,4.2)\,\mu\mathrm m$ with P1 and $(5,4)\,\mu\mathrm m$ with P2. We used $\kappa_{\mathrm n}=200\,\mu\mathrm m/\mathrm s$ for the principal comparisons, including the three diffusivity ratios above, and examined additional nuclear permeabilities in a noiseless series. The nuclear volume remains fixed as its center is displaced (Fig.~\ref{fig:M2mesh}).

For M3, we introduced $N=0,1,5,20$ prolate, membrane-bounded aqueous inclusions with P1 and $N=0,1,10,60$ with P2, with a concentric nucleus at $\kappa_{\mathrm n}=200\,\mu\mathrm m/\mathrm s$ (Fig.~\ref{fig:M3geom}). The $N=0$ geometry is the corresponding M1 control. Increasing $N$ at fixed inclusion dimensions also increases the occupied volume. Each inclusion was a prolate spheroid with semiaxis ratio $2{:}1{:}1$, with semiaxes approximately $(1.48,0.74,0.74)\,\mu\mathrm m$ for the cells examined with P1 and $(0.68,0.34,0.34)\,\mu\mathrm m$ for those examined with P2. The largest populations fill 4.704\% (P1) and 3.80\% (P2) of the total cell volume, corresponding to approximately 6.0\% and 7.8\% of the extranuclear cytoplasmic volume, respectively. These percentages are comparable in scale to reported mitochondrial occupancies and provide morphological context for the idealized inclusions \parencite{Wen2017MCF7,Wang2026SomaticMito}. All aqueous regions have equal intrinsic diffusivity in these comparisons; where validated, inclusion permeability takes $\kappa_{\mathrm o}=0,20,200,\infty\,\mu\mathrm m/\mathrm s$.

\begin{table}[tbp]
\centering
\caption{Cellular geometries and principal parameter settings by model. P1 and P2 denote the acquisition settings in Table~\ref{tab:pgse}; the tested parameter combinations are described in the text. Radii are in $\mu$m and diffusivities in $\mu$m$^2$/ms.}
\label{tab:design}
\small
\setlength{\tabcolsep}{4pt}
\begin{tabular}{@{}>{\raggedright\arraybackslash}p{0.10\linewidth}>{\raggedright\arraybackslash}p{0.42\linewidth}>{\raggedright\arraybackslash}p{0.38\linewidth}@{}}
\toprule
Model & Geometry and cell-size regimes & Varied properties \\
\midrule
M0 & $R_{\mathrm c}=3,5,7,9,11,13,15$; $D=0.6$ or $2$ & Homogeneous-sphere signal and fitting controls \\
M1 & P1: $R_{\mathrm c}=7,9$, $R_{\mathrm n}/R_{\mathrm c}=0.6$, $D_{\mathrm c}=2$; P2: $R_{\mathrm c}=3,5$, $R_{\mathrm n}/R_{\mathrm c}=0.8$, $D_{\mathrm c}=0.6$ & Nuclear permeability $\kappa_{\mathrm n}$ and $D_{\mathrm n}/D_{\mathrm c}$ \\
M2 & P1: $(R_{\mathrm c},R_{\mathrm n})=(7,4.2)$; P2: $(5,4)$ & Nuclear displacement $d/(R_{\mathrm c}-R_{\mathrm n})=0,1/3,2/3$ \\
M3 & Same nucleus as M2 but concentric; P1: $N=0,1,5,20$; P2: $N=0,1,10,60$ & Inclusion number, occupied volume and membrane permeability $\kappa_{\mathrm o}$ \\
\bottomrule
\end{tabular}
\end{table}

\subsection{Spectral reference signals and M0 approximations}
Reference signals for M0 and M1 were calculated using the finite-PGSE spectral formulation (Eq.~\eqref{eq:spectral_pgse}), with direct matrix exponentials and bases of 930 and 600 spatial modes, respectively. For repeated homogeneous-sphere fitting, we used two signal approximations: \emph{M0--GPA}, evaluated using 128 spherical-Bessel roots, and \emph{M0--Strang}, using 150 spatial modes and 64 splitting subdivisions per gradient pulse. The GPA implementation was compared with independently implemented sphere-signal calculations \parencite{E07,P43}. The calculation of the M0--Strang model combines Strang splitting with precomputed phase factors, following the computational strategy previously described for diffusion on a cylindrical surface \parencite{CanalesRodriguez2026CylSurface}. The corresponding speed-ups of M0--Strang with respect to an equivalent implementation using the same 150 modes and the matrix exponential \texttt{expm} were approximately $15$-fold and $20$-fold for the P1 and P2 protocols, respectively.

The numerical stability of these calculations was evaluated for representative radii, diffusivities and permeabilities, including selected limiting cases, using spectral refinements and comparisons with independent implementations. For the tested M0 generating configurations, M0--Strang differed from the 930-mode direct spectral reference by at most $3.1\times10^{-4}S_0$. Increasing the spectral resolution beyond 600 modes changed the tested M1 signals by less than $10^{-8}S_0$. Comparisons with the original nodal SpinDoctor solver in separate concentric benchmark cases showed a maximum difference of $7.4\times10^{-4}S_0$ \parencite{E09}.

\subsection{Three-dimensional finite-element geometry and signal calculation}
The intracellular geometries for M2 and M3 were constructed as three-dimensional aqueous domains bounded by spherical or ellipsoidal surfaces and discretized with tetrahedral meshes generated using TetGen \parencite{P55}. Diffusion eigenfunctions and eigenvalues, including the coupling across permeable membranes, were calculated using SpinDoctor \parencite{E09,P47} and used in the finite-PGSE spectral formulation. The nucleus in M2 was displaced within the fixed spherical outer boundary. For M3, inclusion positions and orientations were chosen with minimum surface separations of $0.35\,\mu\mathrm m$ (P1) and $0.10\,\mu\mathrm m$ (P2) from neighboring inclusions and the nuclear or outer cell membranes.

\begin{figure}[p]
\centering
\includegraphics[width=0.97\textwidth,height=0.79\textheight,keepaspectratio]{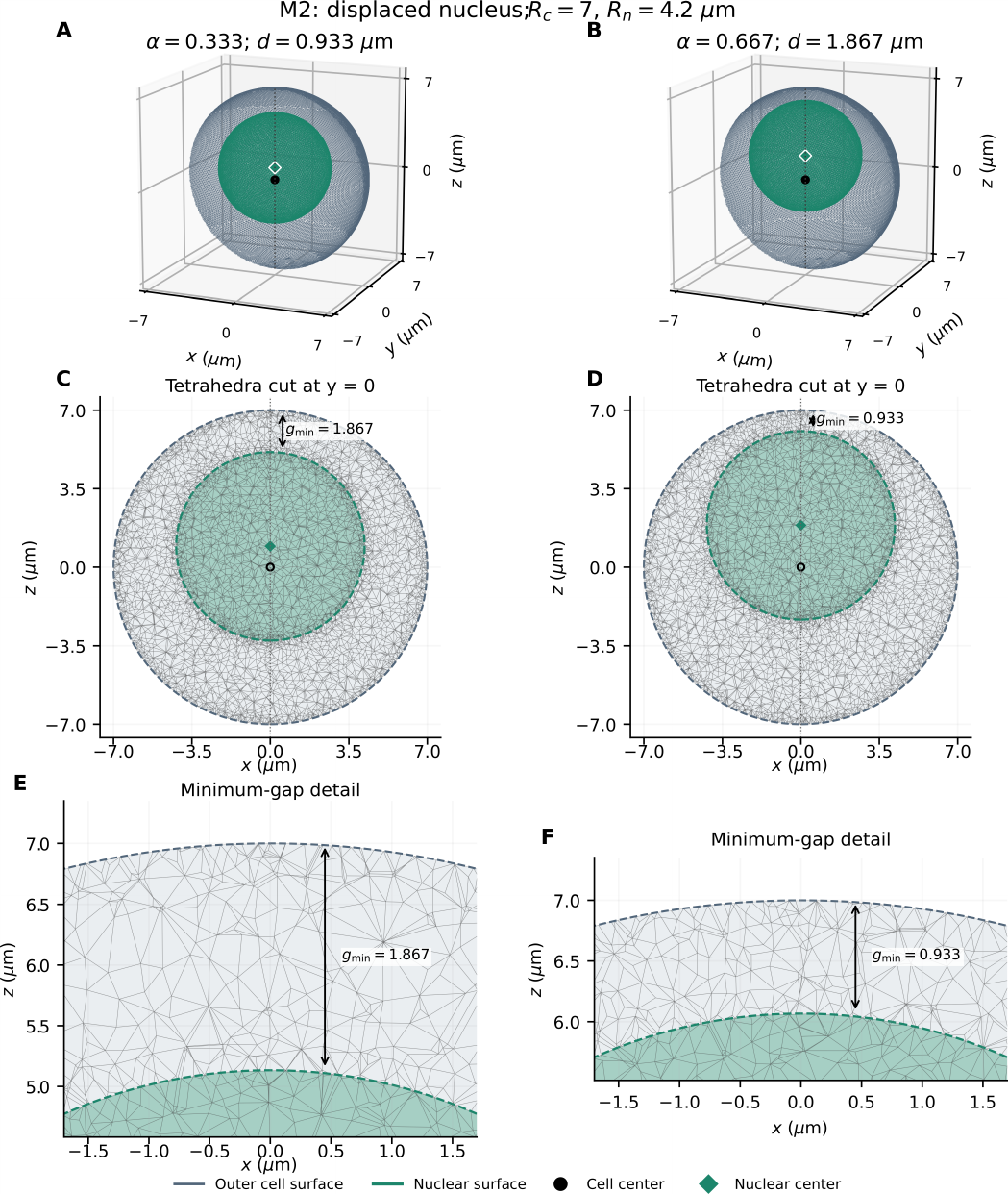}
\caption{M2 geometries with nuclear displacement $d/(R_{\mathrm c}-R_{\mathrm n})=1/3$ (left column: A, C, E) and $2/3$ (right column: B, D, F), for $R_{\mathrm c}=7\,\mu\mathrm m$ and $R_{\mathrm n}=4.2\,\mu\mathrm m$. (A,B) Three-dimensional cell and nuclear boundaries with the surface mesh. (C,D) Tetrahedral-mesh sections at $y=0$, showing the displaced nuclei. (E,F) Magnified views of the narrowest gap between the nuclear and outer cell surfaces, illustrating the local mesh resolution.}
\label{fig:M2mesh}
\end{figure}

\begin{figure}[p]
\centering
\includegraphics[width=0.97\textwidth,height=0.79\textheight,keepaspectratio]{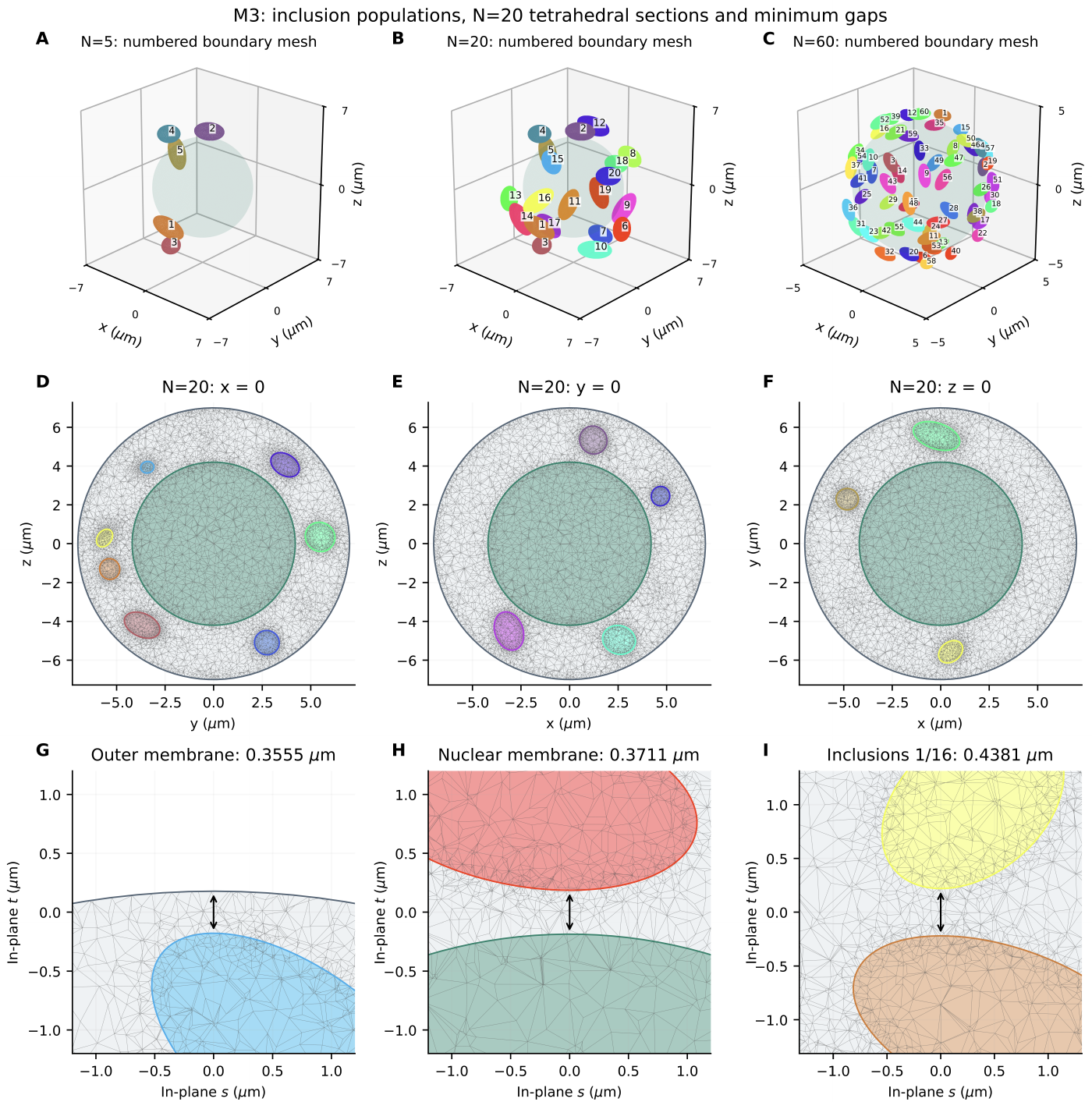}
\caption{Representative M3 geometries and tetrahedral meshes. (A--C) Nucleus and membrane-bounded inclusions for $N=5$, $20$ and $60$ (left to right); A--B show cells with $R_{\mathrm c}=7\,\mu\mathrm m$ examined with P1, whereas C shows a cell with $R_{\mathrm c}=5\,\mu\mathrm m$ examined with P2. The outer cell surface is omitted for visibility. (D--F) Tetrahedral sections of the $R_{\mathrm c}=7\,\mu\mathrm m$, $N=20$ cell at $x=0$, $y=0$ and $z=0$, showing the nucleus, selected inclusions and the outer cell boundary. (G--I) Enlarged mesh regions of the same $N=20$ cell illustrating the minimum surface separations between an inclusion and the outer membrane, between an inclusion and the nuclear membrane, and between two inclusions (left to right).}
\label{fig:M3geom}
\end{figure}

The production meshes contained approximately $3.4\times10^5$--$6.8\times10^5$ tetrahedra for M2 and $7.3\times10^5$--$5.1\times10^6$ for M3. The M2 calculations retained 400--600 spatial modes per connected block; impermeable nuclear interfaces were evaluated using independent nuclear and cytoplasmic blocks. For M3 with impermeable inclusions, spectral contributions from disconnected aqueous compartments were calculated separately and combined according to their volumes, retaining additional modes within the inclusions; the largest populations required up to 6600 spatial eigenmodes distributed across these blocks. For the M3 configurations with finite inclusion permeability, globally coupled bases of 1200--1400 modes were used. The representative geometries and meshes are illustrated in Figures~\ref{fig:M2mesh} and \ref{fig:M3geom}.

The numerical stability of these calculations was evaluated for representative geometries and physical parameters, including selected extreme nuclear displacements, inclusion populations and permeability limits, through mesh and spectral refinements, angular-integration checks, and comparisons with analytical concentric or transparent-interface controls. For the tested M2 concentric controls, differences from analytical signals were below $2\times10^{-4}S_0$; additional mesh refinement changed selected finite-permeability M3 signals by less than $5.3\times10^{-5}S_0$. Under P2 with 60 inclusions, only impermeable and fully transparent inclusion limits were analyzed, because higher-resolution spectral validation of finite-permeability cases could not be completed within the available 64 GB of RAM on the computer used for the FEM calculations.

\subsection{Spherical means and synthetic magnitude data}\label{sec:means_noise}
The spherical mean (powder-averaged signal) was the primary dMRI observable for all four geometries. Averaging over gradient directions provides a rotationally invariant signal \parencite{Eden2003Powder,Kaden2016SphericalMean}, as in related diffusion MRI studies \parencite[e.g.,][]{E07,P43,Barakovic2023AxonRadius}. 

For each shell $j$ of P1 or P2, we generated synthetic noisy magnitude measurements (Table~\ref{tab:pgse}) along the $N_j$ diffusion gradient directions, with $S_0=1$:

\begin{equation}
 y_{j}=\sqrt{\bigl(S_0E_j^{\mathrm{gen}}+\varepsilon_{1,j}\bigr)^2+\varepsilon_{2,j}^{\,2}},
 \label{eq:rice_noise}
\end{equation}

where $E_j^{\mathrm{gen}}$ is the normalized noise-free dMRI signal of the generating geometry along the jth diffusion gradient direction, and $\varepsilon_{1,j}$ and $\varepsilon_{2,j}$ are independent, zero-mean Gaussian noise components with standard deviation $\sigma=S_0/\mathrm{SNR}$. Measurements were averaged within each shell to obtain the noisy shell mean $\bar y_j$ used for fitting. We analyzed noise-free signals and 50 independent noise realizations at SNR 20, 50 and 100 for M0, and at SNR 50 for M1--M3.

\subsection{Homogeneous-sphere radius fitting}
Cell radius was estimated by fitting the normalized homogeneous-sphere dMRI signal $E_j(\boldsymbol\theta)$, with $j=0$ denoting the $b=0$ acquisition and $E_0(\boldsymbol\theta)=1$. We considered two fitting strategies. In fixed-diffusivity fits, $\boldsymbol\theta=(R)$, with $D$ set to the generating cytoplasmic diffusivity (or the intrinsic diffusivity for M0). This strategy was used for GPA under P1 because the fixed pulse timings do not permit independent identification of $R$ and $D$ within the GPA model. In joint fits, $\boldsymbol\theta=(R,D)$, with both parameters estimated from the signal; these included M0--Strang under P1 and GPA and M0--Strang under P2. Radius was constrained to $R\in[2,20]~\mu\mathrm m$ in both strategies, and the fitted homogeneous-sphere diffusivity parameter to $D\in[0.3,3]~\mu\mathrm m^2/\mathrm{ms}$.

We fitted the noisy shell-mean signals $\bar y_j$, including the mean of the $b=0$ measurements, by minimizing the weighted sum of squared differences between the observations and the homogeneous-sphere model-predicted signals. Each shell and the $b=0$ mean were weighted by the number $N_j$ of independent magnitude measurements contributing to that mean (Table~\ref{tab:pgse}). At each trial value of $R$ or $(R,D)$, the common amplitude $S_0$ was set to its unconstrained weighted least-squares minimizer using all shell means, including the $b=0$ mean. Thus only $R$ or $(R,D)$ required nonlinear optimization.

Parameter estimation used bounded multistart L-BFGS-B optimization in SciPy \parencite{Virtanen2020SciPy}, with deterministic screening of initial candidates within the specified bounds. The selected solution was subsequently refined using SciPy's bounded trust-region reflective least-squares algorithm, initialized from the L-BFGS-B result, as a numerical safeguard against premature termination.

\subsection{Evaluation metrics}
The percentage error in the fitted radius for realization $k$ was defined relative to the true outer cell radius $R_{\mathrm c}$:

\begin{equation}
e_{R,k}=100\,\frac{\widehat R_k-R_{\mathrm c}}{R_{\mathrm c}}.
\label{eq:radius_error}
\end{equation}

Across $K=50$ noise realizations, we report the mean signed error (bias), standard deviation, and root mean square of these percentage errors:

\begin{equation}
\begin{aligned}
\mathrm{bias}_R&=\frac{1}{K}\sum_{k=1}^{K}e_{R,k},\\
\mathrm{RMSE}_R&=\left(\frac{1}{K}\sum_{k=1}^{K}e_{R,k}^2\right)^{1/2}.
\end{aligned}
\label{eq:radius_rmse}
\end{equation}

Thus, $\mathrm{RMSE}_R$ is the relative root-mean-square error of the radius, reported in percent. For joint M0 fits, $\mathrm{RMSE}_D$ denotes the analogous relative root-mean-square error of the fitted diffusivity $D$. For M2 and M3, we isolated the additional effect of displacement or inclusions relative to a matched concentric-nucleus M1 control using

\begin{equation}
\Delta e_R=e_R^{\mathrm{M2/M3}}-e_R^{\mathrm{M1}},
\label{eq:additional_error}
\end{equation}

equivalently expressed as the change in fitted radius divided by the true radius, $100(\widehat R^{\mathrm{M2/M3}}-\widehat R^{\mathrm{M1}})/R_{\mathrm c}$, in percent of $R_{\mathrm c}$. The paired M1 control has $\Delta e_R=0$ by definition. Noise-free and noisy estimates were evaluated separately; when $D$ was fitted, we also inspected its estimates, the estimated amplitude $S_0$ and the signal-fitting residuals.

\clearpage
\section{Results}

\subsection{M0: Homogeneous spherical cell}
\begin{figure}[!htbp]
\centering
\includegraphics[width=0.98\textwidth,height=0.78\textheight,keepaspectratio]{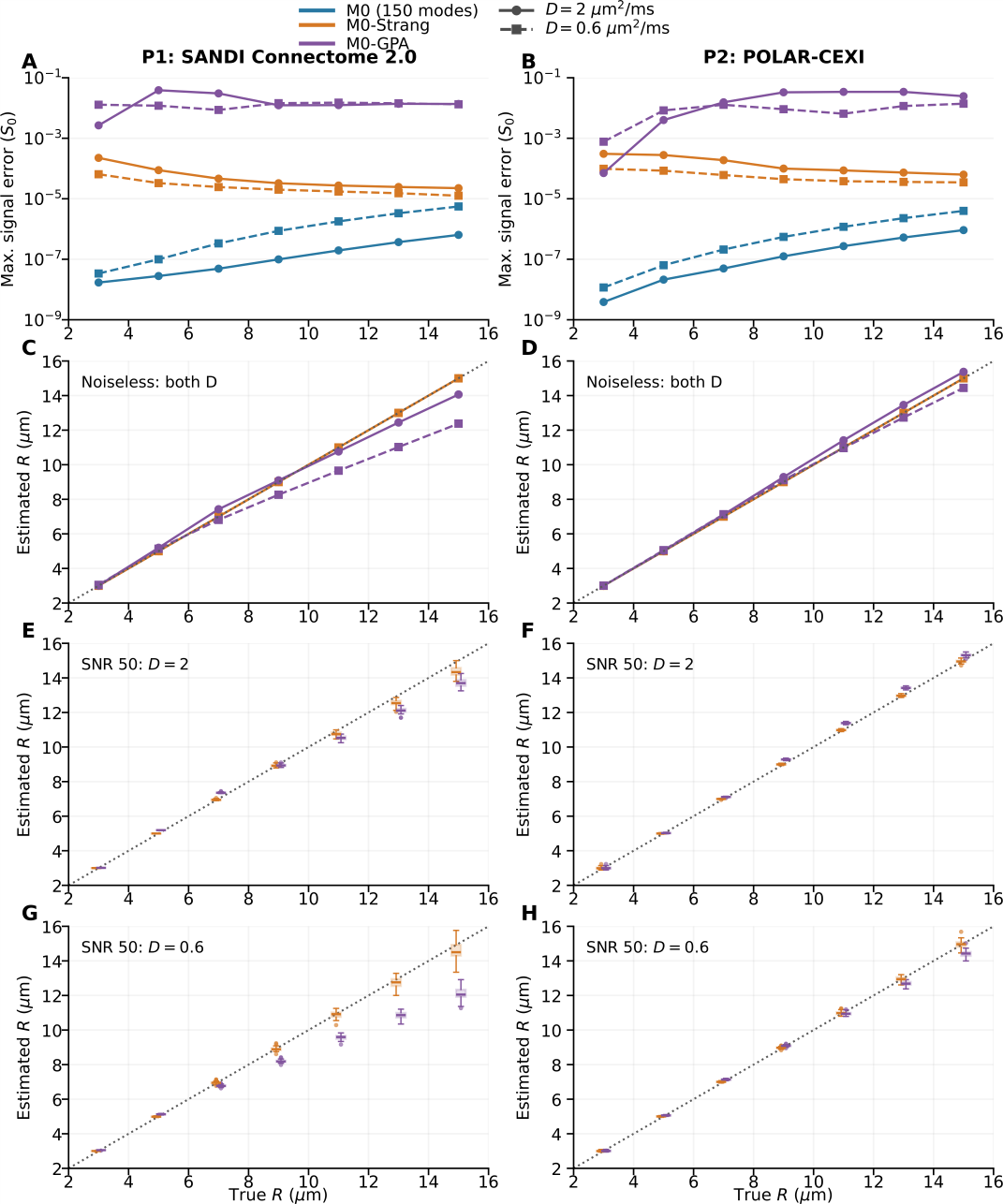}
\caption{Comparison of M0--Strang and M0--GPA signal approximations and the resulting homogeneous-sphere radius estimates. The left (A,C,E,G) and right (B,D,F,H) columns correspond to acquisitions P1 and P2, respectively. Panels A--B show the maximum absolute signal difference relative to the 930-mode direct M0 reference; C--D show estimates from noise-free signals, and E--F and G--H show results at SNR 50 for intrinsic diffusivities $D=2$ and $0.6\,\mu\mathrm m^2/\mathrm{ms}$, respectively. In every radius fit, $D$ was fixed to its true generating value. The direct 150-mode calculation, shown only in panels A--B, provides a numerical control for M0--Strang and was not used for fitting. Boxes summarize 50 noise realizations.}
\label{fig:M0fixed}
\end{figure}

Figure~\ref{fig:M0fixed} compares the signal approximations M0--Strang and M0--GPA against the 930-mode M0 reference, together with the corresponding radius estimates obtained with $D$ fixed to its true value. Because the reference signals were also generated using M0, this experiment distinguishes errors caused by the signal approximations from those introduced by measurement noise. Across the generating configurations, the maximum absolute signal discrepancies were $3.06\times10^{-4}S_0$ for M0--Strang and $3.87\times10^{-2}S_0$ for M0--GPA. For noise-free signals, the absolute relative radius errors were below $0.08\%$ for M0--Strang and ranged from approximately $0.04\%$ to $17.48\%$ for M0--GPA. The largest M0--GPA error occurred for $R=15\,\mu\mathrm m$ and $D=0.6\,\mu\mathrm m^2/\mathrm{ms}$ with the P1 acquisition.

At SNR 50, the P1 acquisition gave relative radius $\mathrm{RMSE}_R$ values of $0.18$--$4.58\%$ for M0--Strang and $0.55$--$19.54\%$ for M0--GPA. For the P2 acquisition, the corresponding ranges were $0.27$--$2.25\%$ and $0.59$--$4.11\%$, respectively (Fig.~\ref{fig:M0fixed}). In all these fits, diffusivity was fixed to the generating value.

\begin{figure}[!htbp]
\centering
\includegraphics[width=0.98\textwidth,height=0.78\textheight,keepaspectratio]{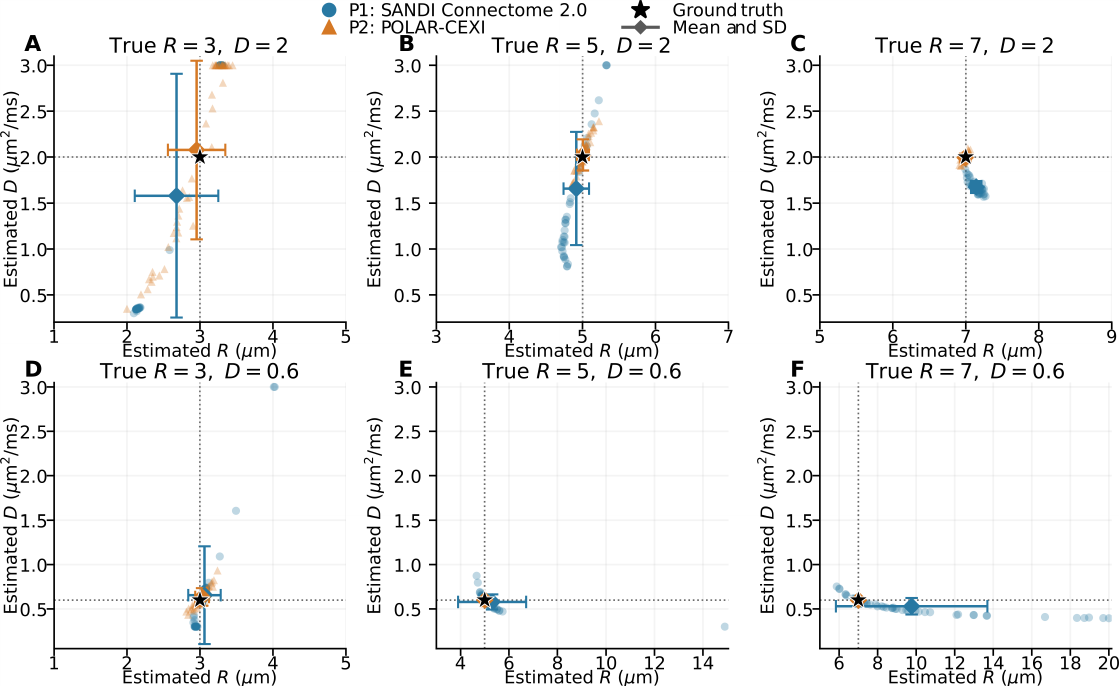}
\caption{Joint estimates of outer-cell radius $R$ and intrinsic diffusivity $D$ obtained with M0--Strang for P1 (orange) and P2 (blue), for $D=2$ (A--C) and $D=0.6\,\mu\mathrm m^2/\mathrm{ms}$ (D--F). The figure shows M0--Strang only; its P2 comparison with joint M0--GPA fitting is quantified in Table~\ref{tab:M0_P2_joint}.}
\label{fig:M0joint}
\end{figure}

Figure~\ref{fig:M0joint} presents the joint $(R,D)$ estimates obtained with M0--Strang, while Table~\ref{tab:M0_P2_joint} provides the complementary comparison with M0--GPA for the P2 acquisition. With P1, joint estimation using M0--Strang was substantially less precise for certain combinations of radius and intrinsic diffusivity: the radius $\mathrm{RMSE}_R$ reached $21.71\%$ for $(R,D)=(3\,\mu\mathrm m,2\,\mu\mathrm m^2/\mathrm{ms})$ and $68.20\%$ for $(7\,\mu\mathrm m,0.6\,\mu\mathrm m^2/\mathrm{ms})$. Joint $(R,D)$ estimation with M0--GPA was not performed for P1 because its fixed-timing acquisition does not permit simultaneous estimation of both parameters within that approximation.

With P2, the varying diffusion-encoding timings permitted joint $(R,D)$ estimation using both M0--Strang and M0--GPA. For $R=5$--$7\,\mu\mathrm m$, the relative radius $\mathrm{RMSE}_R$ was $0.47$--$1.64\%$ for M0--Strang and $1.34$--$2.37\%$ for M0--GPA; the corresponding relative diffusivity $\mathrm{RMSE}_D$ values were $2.22$--$8.47\%$ and $3.40$--$9.20\%$ (Table~\ref{tab:M0_P2_joint}). At $R=3\,\mu\mathrm m$ and $D=2\,\mu\mathrm m^2/\mathrm{ms}$, however, both methods gave approximately $13\%$ radius $\mathrm{RMSE}_R$ and $48\%$ diffusivity $\mathrm{RMSE}_D$, with many diffusivity estimates at the parameter bounds. Thus, joint recovery remained imprecise for this parameter combination.

Overall, M0--Strang generally reduced the systematic radius error associated with M0--GPA, particularly for fixed-$D$ estimation using P1. Joint $(R,D)$ estimation gave relatively small errors for most tested M0 configurations with P2, but was less precise for selected combinations of radius and diffusivity, even when the generating and fitting geometries were identical.

\begin{table}[H]
\centering
\caption{Joint estimation of radius $R$ and intrinsic diffusivity $D$ for the homogeneous-sphere model M0 using M0--Strang and M0--GPA under acquisition P2 (SNR 50; 50 realizations per configuration). $\mathrm{RMSE}_R$ and $\mathrm{RMSE}_D$ denote the relative root mean square errors of radius and diffusivity, respectively, in percent. Both estimators were applied to identical synthetic observations.}
\label{tab:M0_P2_joint}
\small
\setlength{\tabcolsep}{4pt}
\begin{tabular}{@{}r r rr rr@{}}
\toprule
& & \multicolumn{2}{c}{$\mathrm{RMSE}_R$ (\%)} & \multicolumn{2}{c}{$\mathrm{RMSE}_D$ (\%)} \\
\cmidrule(lr){3-4}\cmidrule(l){5-6}
$R$ ($\mu$m) & $D$ ($\mu$m$^2$/ms) & M0--Strang & M0--GPA & M0--Strang & M0--GPA \\
\midrule
3 & 0.6 & 3.26 & 3.40 & 17.42 & 17.78 \\
3 & 2.0 & 13.07 & 13.12 & 48.27 & 48.08 \\
5 & 0.6 & 0.57 & 1.34 & 3.68 & 3.76 \\
5 & 2.0 & 1.64 & 1.94 & 8.47 & 9.20 \\
7 & 0.6 & 0.64 & 2.37 & 2.42 & 3.40 \\
7 & 2.0 & 0.47 & 2.01 & 2.22 & 3.56 \\
\bottomrule
\end{tabular}
\end{table}

\FloatBarrier
\subsection{M1: Concentric nucleus}
\begin{figure}[!htbp]
\centering
\includegraphics[width=0.98\textwidth,height=0.76\textheight,keepaspectratio]{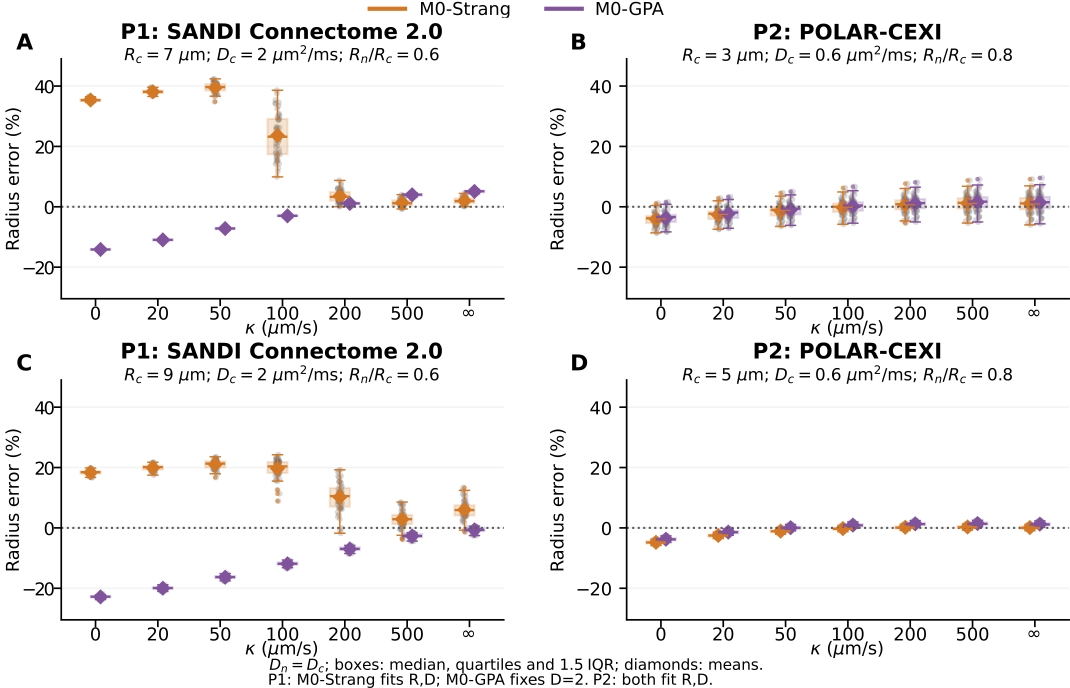}
\caption{Nuclear-envelope permeability dependence of the estimated outer-cell radius for cells analyzed using P1 (A,C: $R_{\mathrm c}=7,9\,\mu\mathrm m$) and P2 (B,D: $R_{\mathrm c}=3,5\,\mu\mathrm m$), with $D_{\mathrm n}=D_{\mathrm c}$. Under P1, the panels compare joint $(R,D)$ estimation with M0--Strang and fixed-$D$ estimation with M0--GPA; the additional fixed-$D$ M0--Strang results are given in Table~\ref{tab:M1_selected}. Under P2, both methods jointly estimate $(R,D)$. Boxes summarize 50 noisy estimates.}
\label{fig:M1permeability}
\end{figure}

Figure~\ref{fig:M1permeability} shows how nuclear-envelope permeability affected the estimated outer-cell radius for two cell sizes examined with each acquisition protocol. For the geometries studied with P1, $R_{\mathrm c}=7$ or $9\,\mu\mathrm m$, $R_{\mathrm n}/R_{\mathrm c}=0.6$ and $D_{\mathrm n}=D_{\mathrm c}=2\,\mu\mathrm m^2/\mathrm{ms}$. Table~\ref{tab:M1_selected} complements the figure by comparing M0--GPA and M0--Strang with $D$ fixed to the true cytoplasmic value, as well as joint $(R,D)$ estimation with M0--Strang. Among the 14 combinations of cell size and nuclear permeability examined with P1, M0--GPA gave lower radius $\mathrm{RMSE}_R$ than fixed-$D$ M0--Strang in 12. For $R_{\mathrm c}=7\,\mu\mathrm m$ at $\kappa_{\mathrm n}=50\,\mu\mathrm m/\mathrm s$, the $\mathrm{RMSE}_R$ values were $7.22\%$ and $12.80\%$, respectively; for $R_{\mathrm c}=9\,\mu\mathrm m$ with an impermeable nuclear envelope, they were $22.86\%$ and $27.12\%$.

When $R$ and $D$ were estimated jointly using M0--Strang with the P1 acquisition, the radius $\mathrm{RMSE}_R$ was $35.38\%$ for a cell with $R_{\mathrm c}=7\,\mu\mathrm m$ and an impermeable nuclear envelope, reached $39.50\%$ at $\kappa_{\mathrm n}=50\,\mu\mathrm m/\mathrm s$, and decreased to $4.04\%$ at $200\,\mu\mathrm m/\mathrm s$ (Table~\ref{tab:M1_selected}). For $R_{\mathrm c}=9\,\mu\mathrm m$, the corresponding joint-fit $\mathrm{RMSE}_R$ remained between $18.36\%$ and $21.06\%$ over $\kappa_{\mathrm n}=0$--$100\,\mu\mathrm m/\mathrm s$. In the low-permeability geometries with $R_{\mathrm c}=7\,\mu\mathrm m$, the mean fitted diffusivity was $0.58$--$0.72\,\mu\mathrm m^2/\mathrm{ms}$, substantially below the intrinsic cytoplasmic value of $2\,\mu\mathrm m^2/\mathrm{ms}$.

For the smaller cells examined with the P2 acquisition, $R_{\mathrm c}=3$ or $5\,\mu\mathrm m$, $R_{\mathrm n}/R_{\mathrm c}=0.8$ and $D_{\mathrm n}=D_{\mathrm c}=0.6\,\mu\mathrm m^2/\mathrm{ms}$; both M0--Strang and M0--GPA estimated $(R,D)$ jointly (right-hand panels of Fig.~\ref{fig:M1permeability}). Across the tested nuclear permeabilities, the radius $\mathrm{RMSE}_R$ for $R_{\mathrm c}=5\,\mu\mathrm m$ ranged from $0.54\%$ to $4.81\%$ with M0--Strang and from $0.53\%$ to $3.80\%$ with M0--GPA. At $R_{\mathrm c}=3\,\mu\mathrm m$, the corresponding ranges were $2.48$--$4.63\%$ and $2.49$--$4.31\%$. For the $R_{\mathrm c}=5\,\mu\mathrm m$ geometries with a fully transparent nuclear interface, varying $D_{\mathrm n}/D_{\mathrm c}$ from $0.7$ to $1.3$ changed the mean diffusivity estimated by M0--Strang from $0.484$ to $0.722\,\mu\mathrm m^2/\mathrm{ms}$, while the radius $\mathrm{RMSE}_R$ remained between $0.51\%$ and $0.59\%$.

The results show that the nuclear barrier can strongly affect homogeneous-sphere radius estimation, with the magnitude and even the sign of the error depending on the fitting constraints. Large radius errors occurred for some low-permeability nuclear geometries examined with P1, whereas the smaller-cell geometries examined with P2 yielded relatively small errors over the tested conditions. For fully transparent nuclear interfaces, the noise-free M0--Strang radius errors remained below $0.49\%$ in magnitude across the diffusivity contrasts studied, although the fitted homogeneous diffusivity varied appreciably with $D_{\mathrm n}/D_{\mathrm c}$.

\begin{table}[tbp]
\centering
\caption{Relative outer-radius $\mathrm{RMSE}_R$ (\%) under P1 at SNR 50, for $R_{\mathrm c}=7$ and $9\,\mu\mathrm m$, $R_{\mathrm n}/R_{\mathrm c}=0.6$ and $D_{\mathrm n}=D_{\mathrm c}=2\,\mu\mathrm m^2/\mathrm{ms}$. For both fixed-$D$ estimators, $D$ is held at $2\,\mu\mathrm m^2/\mathrm{ms}$; the joint M0--Strang fit estimates $(R,D)$.}
\label{tab:M1_selected}
\small
\setlength{\tabcolsep}{4pt}
\begin{tabular}{@{}r r r r r@{}}
\toprule
$R_{\mathrm c}$ ($\mu$m) & $\kappa_{\mathrm n}$ ($\mu$m/s) & M0--Strang fixed $D$ & M0--GPA fixed $D$ & M0--Strang joint $(R,D)$ \\
\midrule
7 & 0 & 19.04 & 14.15 & 35.38 \\
7 & 20 & 16.23 & 10.97 & 38.12 \\
7 & 50 & 12.80 & 7.22 & 39.50 \\
7 & 100 & 8.80 & 3.02 & 24.72 \\
7 & 200 & 4.80 & 1.14 & 4.04 \\
7 & 500 & 1.93 & 3.99 & 1.73 \\
7 & $\infty$ & 0.79 & 5.10 & 2.23 \\
\midrule
9 & 0 & 27.12 & 22.86 & 18.36 \\
9 & 20 & 23.37 & 19.99 & 19.96 \\
9 & 50 & 18.18 & 16.36 & 21.06 \\
9 & 100 & 12.64 & 11.92 & 19.90 \\
9 & 200 & 7.66 & 7.01 & 11.28 \\
9 & 500 & 3.49 & 2.76 & 4.03 \\
9 & $\infty$ & 1.22 & 1.03 & 6.76 \\
\bottomrule
\end{tabular}
\end{table}

\FloatBarrier
\subsection{M2: Displaced nucleus}
\begin{figure}[!htbp]
\centering
\includegraphics[width=0.98\textwidth,height=0.78\textheight,keepaspectratio]{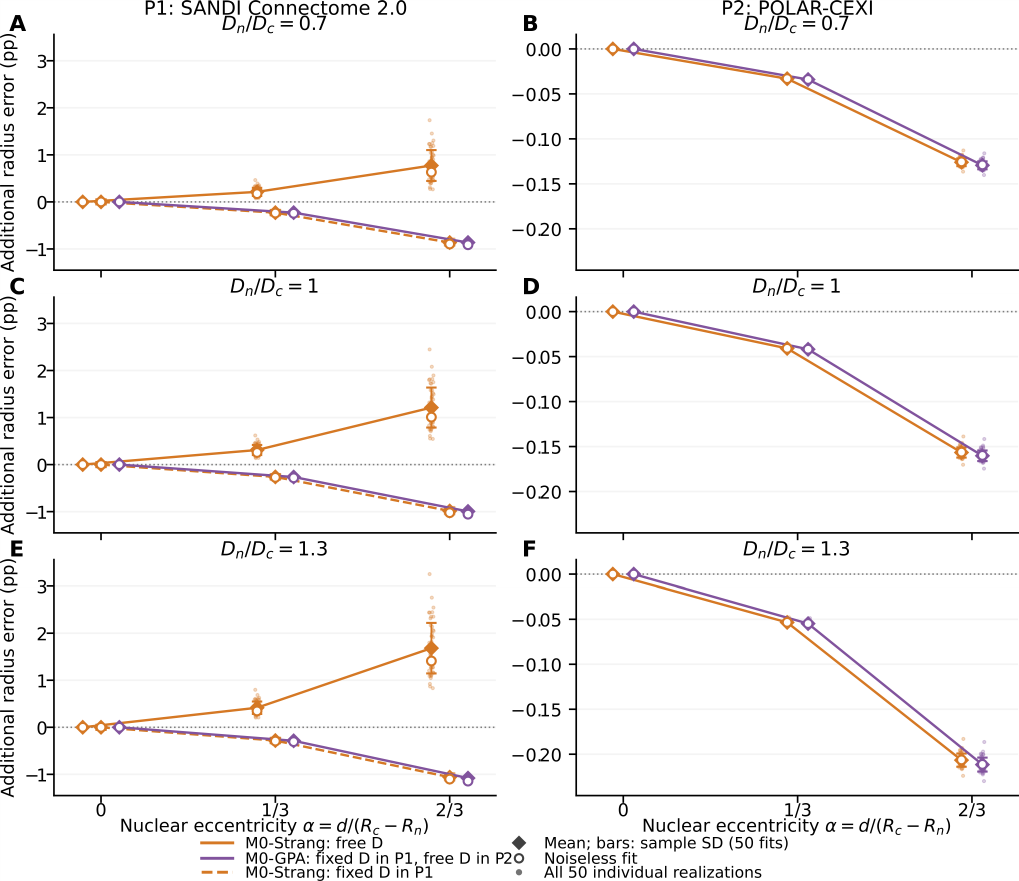}
\caption{Additional relative outer-radius error $\Delta e_R$ from nuclear displacement, measured against the matched concentric M1 control and expressed as a percentage of the true outer radius. P1 uses $R_{\mathrm c}=7\,\mu\mathrm m$, $R_{\mathrm n}=4.2\,\mu\mathrm m$; P2 uses $R_{\mathrm c}=5\,\mu\mathrm m$, $R_{\mathrm n}=4\,\mu\mathrm m$. The principal nuclear permeability is $200\,\mu\mathrm m/\mathrm s$; panels A--B, C--D and E--F show nuclear-to-cytoplasmic diffusivity ratios of $0.7$, $1$ and $1.3$, respectively. Identical noise draws were used for the paired displacement conditions.}
\label{fig:M2effect}
\end{figure}

Figure~\ref{fig:M2effect} shows the additional relative radius error $\Delta e_R$ caused by nuclear displacement, compared with the matched concentric M1 control defined in Methods. For the cells examined with P1, $R_{\mathrm c}=7\,\mu\mathrm m$, $R_{\mathrm n}=4.2\,\mu\mathrm m$ and $D_{\mathrm c}=2\,\mu\mathrm m^2/\mathrm{ms}$; for those examined with P2, $R_{\mathrm c}=5\,\mu\mathrm m$, $R_{\mathrm n}=4\,\mu\mathrm m$ and $D_{\mathrm c}=0.6\,\mu\mathrm m^2/\mathrm{ms}$. The main comparisons used $\kappa_{\mathrm n}=200\,\mu\mathrm m/\mathrm s$ and $D_{\mathrm n}/D_{\mathrm c}=0.7,1,1.3$. A displacement of zero corresponds to the concentric M1 control, for which $\Delta e_R=0$ by construction.

Using the P1 acquisition, at the largest displacement $d=2(R_{\mathrm c}-R_{\mathrm n})/3$, the mean additional radius error at SNR 50 ranged from $+0.77\%$ to $+1.68\%$ of $R_{\mathrm c}$ with joint $(R,D)$ M0--Strang fitting, across the three diffusivity ratios. With $D$ fixed, M0--Strang and M0--GPA instead gave changes of approximately $-0.86\%$ to $-1.08\%$. For P2, both jointly fitted estimators produced smaller negative changes of approximately $-0.13\%$ to $-0.21\%$ of $R_{\mathrm c}$. In a separate noise-free analysis varying nuclear permeability with $D_{\mathrm n}=D_{\mathrm c}$, the largest sampled displacement effect was $+3.57\%$ for joint M0--Strang with P1 at $\kappa_{\mathrm n}=100\,\mu\mathrm m/\mathrm s$. In the fully transparent limit with equal intrinsic diffusivities, nuclear displacement produced no meaningful change in the estimated radius.

Across the main configurations, displacement contributed only a small additional radius error relative to the concentric nucleus, despite variation in its sign with the estimator and fitting constraints. The nuclear barrier itself had a substantially larger effect in some M1 configurations. This limited sensitivity to nuclear position supports using a concentric nucleus in the subsequent inclusion experiments under the conditions considered here.

\FloatBarrier
\subsection{M3: Intracellular organelle-like inclusions}
\begin{figure}[!htbp]
\centering
\includegraphics[width=0.98\textwidth,height=0.78\textheight,keepaspectratio]{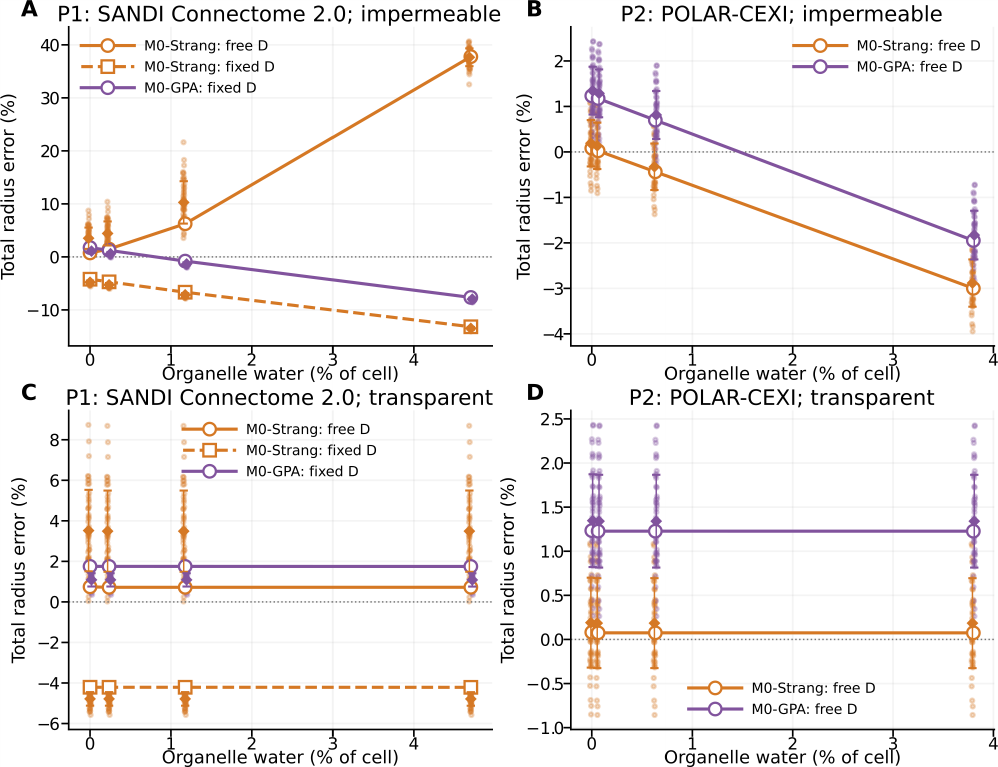}
\caption{Total relative radius error for M3 as a function of the water-volume fraction occupied by the inclusions. Panels A,C show a cell with $R_{\mathrm c}=7\,\mu\mathrm m$ and $D_{\mathrm n}=D_{\mathrm c}=2\,\mu\mathrm m^2/\mathrm{ms}$ examined with P1; panels B,D show a cell with $R_{\mathrm c}=5\,\mu\mathrm m$ and $D_{\mathrm n}=D_{\mathrm c}=0.6\,\mu\mathrm m^2/\mathrm{ms}$ examined with P2. Panels A--B and C--D show impermeable and transparent inclusion limits, respectively. The inclusion-water fraction increases with the number of inclusions, while their individual dimensions remain fixed. Estimates correspond to SNR 50.}
\label{fig:M3total}
\end{figure}

Figure~\ref{fig:M3total} shows the total outer-radius error as inclusion number and occupied water volume increase, with the matched concentric M1 geometry shown as the $N=0$ control. The cells examined with the P1 acquisition had $R_{\mathrm c}=7\,\mu\mathrm m$, $R_{\mathrm n}=4.2\,\mu\mathrm m$, $D_{\mathrm n}=D_{\mathrm c}=2\,\mu\mathrm m^2/\mathrm{ms}$ and $\kappa_{\mathrm n}=200\,\mu\mathrm m/\mathrm s$. For impermeable inclusions ($\kappa_{\mathrm o}=0$), the radius $\mathrm{RMSE}_R$ at SNR 50 for joint $(R,D)$ M0--Strang fitting changed from $4.04\%$ with $N=0$ to $11.01\%$ with $N=5$ and $37.69\%$ with $N=20$, although the latter population occupied only $4.704\%$ of the cell volume. At $N=20$, fixed-$D$ M0--Strang and M0--GPA yielded $\mathrm{RMSE}_R$ values of $13.48\%$ and $7.98\%$, respectively (Table~\ref{tab:M3_selected}). For noise-free signals, the joint M0--Strang radius error was $+0.74\%$ at $N=0$ and $+37.77\%$ at $N=20$.

For the cells examined with P2, $R_{\mathrm c}=5\,\mu\mathrm m$, $R_{\mathrm n}=4\,\mu\mathrm m$, $D_{\mathrm n}=D_{\mathrm c}=0.6\,\mu\mathrm m^2/\mathrm{ms}$ and $\kappa_{\mathrm n}=200\,\mu\mathrm m/\mathrm s$; both methods estimated $(R,D)$ jointly (right-hand panels of Fig.~\ref{fig:M3total}). A population of $N=60$ impermeable inclusions occupied $3.80\%$ of the cell volume and gave radius $\mathrm{RMSE}_R$ values of $2.93\%$ for M0--Strang and $1.90\%$ for M0--GPA, compared with $0.54\%$ and $1.44\%$ for their respective $N=0$ controls. The mean additional radius errors induced by the inclusions were approximately $-3\%$ of $R_{\mathrm c}$ for both methods, contrasting with the positive joint M0--Strang shift found for the larger cell examined with P1.

\begin{figure}[!htbp]
\centering
\includegraphics[width=0.98\textwidth,height=0.78\textheight,keepaspectratio]{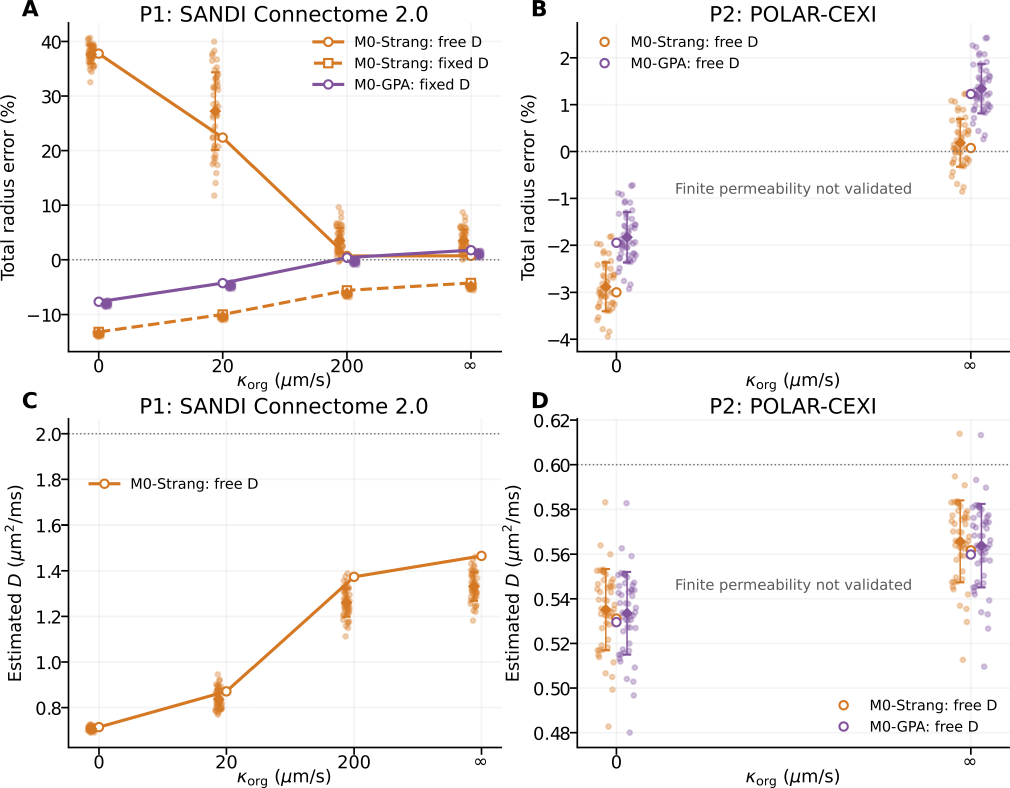}
\caption{Effects of inclusion permeability on relative radius error (A--B) and fitted diffusivity (C--D). Panels A,C: the $N=20$, $R_{\mathrm c}=7\,\mu\mathrm m$ cell examined with P1, using joint M0--Strang and fixed-$D$ M0--Strang/M0--GPA. Panels B,D: the $N=60$, $R_{\mathrm c}=5\,\mu\mathrm m$ cell examined with P2, with joint M0--Strang and M0--GPA; only the validated impermeable and transparent limits are shown. The additional P2 experiment with $N=10$ and finite inclusion permeability is described in the text.}
\label{fig:M3kappa}
\end{figure}

Figure~\ref{fig:M3kappa} examines the dependence of radius estimates and fitted diffusivity on the permeability of the inclusions. For the $N=20$ population in the $R_{\mathrm c}=7\,\mu\mathrm m$ cell examined with P1, increasing $\kappa_{\mathrm o}$ from $20$ to $200\,\mu\mathrm m/\mathrm s$ changed the SNR-50 radius $\mathrm{RMSE}_R$ from $28.12\%$ to $4.22\%$ for joint $(R,D)$ M0--Strang fitting (Table~\ref{tab:M3_selected}), while the corresponding noise-free radius errors changed from $+22.39\%$ to $+0.70\%$. Fixed-$D$ M0--GPA yielded $\mathrm{RMSE}_R$ values of $4.66\%$ and $0.38\%$, respectively. For the $R_{\mathrm c}=5\,\mu\mathrm m$ cell examined with P2, the additional validated finite-permeability configuration contained $N=10$ inclusions with $\kappa_{\mathrm o}=20\,\mu\mathrm m/\mathrm s$. Its radius $\mathrm{RMSE}_R$ was $0.51\%$ for joint M0--Strang and $1.35\%$ for joint M0--GPA. In both cell geometries, making the inclusions fully transparent reproduced the corresponding M1 radius estimates within numerical accuracy.

Table~\ref{tab:M3_selected} also illustrates the compensation of omitted intracellular restrictions through the fitted diffusivity. For the $R_{\mathrm c}=7\,\mu\mathrm m$ cell studied with P1, fitting noise-free signals with joint $(R,D)$ M0--Strang gave $\widehat R=7.052\,\mu\mathrm m$, $\widehat D=1.465\,\mu\mathrm m^2/\mathrm{ms}$ and $\widehat S_0\simeq1.000$ for the $N=0$ control, compared with $\widehat R=9.644\,\mu\mathrm m$, $\widehat D=0.715\,\mu\mathrm m^2/\mathrm{ms}$ and $\widehat S_0\simeq0.985$ for $N=20$ impermeable inclusions. For $N=20$ inclusions with $\kappa_{\mathrm o}=20\,\mu\mathrm m/\mathrm s$, joint M0--Strang gave a noise-free weighted squared signal residual of $2.68\times10^{-3}$ and a $+22.39\%$ radius error. In contrast, fixed-$D$ M0--GPA gave a larger residual of $1.62\times10^{-2}$ but a smaller absolute radius error of $4.24\%$.

In these experiments, homogeneous-sphere fitting gave relatively small radius errors for the smaller cells studied with P2 and for the more permeable inclusions in the larger cell studied with P1. More substantial errors occurred when numerous low-permeability inclusions were present in the latter cell, particularly when diffusivity was estimated jointly with radius. The fitted diffusivity could absorb part of the intracellular restriction without preserving the true outer radius, and a lower signal-fitting residual did not necessarily correspond to a more accurate radius estimate.

\begin{table}[tbp]
\centering
\caption{Relative radius $\mathrm{RMSE}_R$ (\%) for selected P1 M3 configurations ($R_{\mathrm c}=7\,\mu\mathrm m$, $D_{\mathrm c}=2\,\mu\mathrm m^2/\mathrm{ms}$, $\kappa_{\mathrm n}=200\,\mu\mathrm m/\mathrm s$, SNR 50, 50 realizations). $\overline{\widehat D}$ is the mean fitted diffusivity from joint M0--Strang, in $\mu\mathrm m^2/\mathrm{ms}$. The $N=0$ case is the matched M1 control.}
\label{tab:M3_selected}
\small
\setlength{\tabcolsep}{4pt}
\begin{tabular}{@{}l r r r r@{}}
\toprule
Condition & M0--Strang joint & M0--Strang fixed $D$ & M0--GPA fixed $D$ & $\overline{\widehat D}$ \\
\midrule
$N=0$ (M1) & 4.04 & 4.80 & 1.14 & 1.331 \\
$N=20$, $\kappa_{\mathrm o}=0$ & 37.69 & 13.48 & 7.98 & 0.708 \\
$N=20$, $\kappa_{\mathrm o}=20$ & 28.12 & 10.38 & 4.66 & 0.837 \\
$N=20$, $\kappa_{\mathrm o}=200$ & 4.22 & 6.10 & 0.38 & 1.260 \\
$N=20$, $\kappa_{\mathrm o}=\infty$ & 4.02 & 4.80 & 1.13 & 1.331 \\
\bottomrule
\end{tabular}
\end{table}

\FloatBarrier

\section{Discussion}
The present study examined when a homogeneous-sphere diffusion MRI model without internal barriers can recover the outer radius of a cell containing a nucleus and other membrane-bounded structures. In several heterogeneous configurations, the radius remained accurately estimated despite the absence of explicit intracellular compartments in the fitted model. In others, relatively small changes in nuclear or inclusion permeability produced substantial radius errors. The practical validity of the homogeneous approximation therefore depends not only on cellular geometry, but also on membrane properties, diffusion encoding, and the constraints imposed during fitting.

The M0 experiments allowed us to examine separately the accuracy of the homogeneous-sphere signal approximations and the precision of parameter estimates obtained from noisy data. M0--Strang generally agreed more closely with the direct spectral reference than M0--GPA and gave smaller systematic radius errors when intrinsic diffusivity was known. Yet a more accurate forward model did not ensure precise joint estimation of radius and diffusivity. Some correctly specified M0 configurations produced broad parameter distributions even with successful numerical optimization. Acquisition design is therefore another determinant of estimation precision: varying the diffusion-encoding parameters can improve sensitivity to the parameters of interest, as previously emphasized by the POLAR optimization framework \parencite{P54}.

The comparison of P1 and P2 illustrates this dependence without constituting a controlled protocol optimization experiment. With the same gradient-pulse duration $\delta$ and diffusion time $\Delta$ across P1 encodings, M0--GPA does not permit simultaneous estimation of radius and diffusivity. The varied diffusion timings of P2, by contrast, allowed both parameters to be estimated jointly using either M0--GPA or M0--Strang. For most of the homogeneous spheres examined, this gave small radius errors, but estimation remained imprecise for $R=3\,\mu\mathrm m$ and $D=2\,\mu\mathrm m^2/\mathrm{ms}$. The precision of joint estimation therefore depends on the sensitivity of the acquisition to both parameters in the presence of noise.

Internal membranes introduced an additional and distinct source of error. In M1, an impermeable or weakly permeable nuclear envelope could change the apparent cell radius markedly, especially for the larger cells examined with P1. The errors also depended strongly on whether diffusivity was fixed or estimated jointly: allowing $D$ to vary could absorb the influence of nuclear restriction while moving the fitted radius away from the true outer radius. Increasing nuclear-envelope permeability generally reduced this effect, although the errors did not change monotonically for every estimator. A permeability value alone is therefore insufficient to predict the radius bias without specifying the cell geometry, acquisition, and fitting strategy.

The transparent-interface experiments provide an informative complementary case. In the limit of a perfectly permeable nuclear interface, M0--Strang recovered the outer radius with small noise-free errors even when $D_{\mathrm n}\ne D_{\mathrm c}$. The fitted diffusivity changed with the underlying compartmental diffusivities, indicating that an effective homogeneous $D$ can accommodate some intracellular heterogeneity while preserving the outer-radius estimate. However, this compensation may fail when an internal membrane imposes additional restriction, in which case both the adjusted diffusivity and radius can depart substantially from their underlying values.

The displacement of the nucleus was comparatively less influential than its presence. For the main M2 configurations at $\kappa_{\mathrm n}=200\,\mu\mathrm m/\mathrm s$, moving the nucleus from the center to two-thirds of the available gap altered the radius error only modestly relative to the corresponding concentric-nucleus control. The effect varied with permeability and the estimator, but remained small for the principal conditions studied. These findings suggest that explicitly estimating nuclear position may add limited value to cell-radius estimation in similar regimes, and they support our use of a concentric nucleus when examining additional intracellular inclusions in M3.

The inclusion experiments reveal that organelle-like barriers can be important even at modest volume fractions. For the $R_{\mathrm c}=7\,\mu\mathrm m$ cell studied with P1, 20 impermeable inclusions occupied approximately $4.7\%$ of the cell volume, yet joint M0--Strang fitting gave a radius $\mathrm{RMSE}_R$ of $37.7\%$. Increasing inclusion permeability reduced this error considerably in the tested conditions. By contrast, 60 impermeable inclusions in the $R_{\mathrm c}=5\,\mu\mathrm m$ cell examined with P2 produced radius $\mathrm{RMSE}_R$ values below $3\%$ for both estimators. The occupied fraction alone therefore cannot predict the consequences of an internal population: cell and nuclear dimensions, inclusion arrangement, permeability, intrinsic diffusivity, and acquisition all influence the resulting signal and its projection onto a homogeneous model. Because these properties differed between the two scenarios, their numerical error ranges should not be attributed to the acquisition protocol alone.

One notable outcome is that M0--GPA sometimes estimated the radius more accurately than M0--Strang when the generating cell was heterogeneous, despite its poorer representation of diffusion inside a truly homogeneous sphere. These results are consistent with compensation between the GPA signal approximation and the effects of omitted intracellular barriers. Under P1, where both estimators could be compared with $D$ fixed to the same true cytoplasmic value, M0--GPA gave smaller radius $\mathrm{RMSE}_R$ than fixed-$D$ M0--Strang in 12 of the 14 M1 permeability-and-size configurations. The same tendency appeared in several M3 configurations with restrictive inclusions. Thus, for certain P1-like settings, the conventional GPA sphere approximation can be more robust to the omitted structures than the more accurate M0--Strang homogeneous-sphere signal calculation. This conditional advantage must be distinguished from the comparisons involving joint M0--Strang fits, where GPA also benefits from fixing $D$ to its generating value. In experimental data, that value may be uncertain or incorrect, potentially changing the balance between the estimators.

The signal-fitting residual is also an incomplete indicator of the accuracy of parameter estimates. Under model mismatch, a free diffusivity can produce a closer fit to the observed signal while shifting the radius away from its true value. For example, with 20 inclusions of permeability $\kappa_{\mathrm o}=20\,\mu\mathrm m/\mathrm s$, joint M0--Strang produced a smaller noise-free weighted residual than fixed-$D$ M0--GPA, yet a substantially larger radius error. A low residual therefore does not by itself validate the physical interpretation of an estimated radius.

These findings offer an illustrative perspective on gray-matter applications such as SANDI \parencite{E07}, where the intracellular signal is commonly represented using a sphere with fixed diffusivity. For soma-scale cells with $R_{\mathrm c}=7$--$9\,\mu\mathrm m$, $R_{\mathrm n}/R_{\mathrm c}=0.6$, and $D_{\mathrm c}=2\,\mu\mathrm m^2/\mathrm{ms}$, M0--GPA applied to P1 signals yielded radius $\mathrm{RMSE}_R$ values of approximately $1$--$16\%$ at SNR 50 over the explored nuclear permeabilities $\kappa_{\mathrm n}=50$--$500\,\mu\mathrm m/\mathrm s$. At $\kappa_{\mathrm n}=200\,\mu\mathrm m/\mathrm s$, the corresponding $\mathrm{RMSE}_R$ values were $1.14\%$ and $7.01\%$ for $R_{\mathrm c}=7$ and $9\,\mu\mathrm m$, respectively. This permeability range was motivated by the possibility of relatively rapid water exchange through nuclear pores, compared with exchange across neurite membranes investigated using NEXI \parencite{Jelescu2022NEXI}; its upper value has also been considered in previous nuclear modeling \parencite{P37}. Because effective nuclear-envelope permeability is not well established, these values serve as illustrative scenarios. The estimates also assume that the fixed diffusivity equals the true cytoplasmic value, so errors may differ when this assumption is not satisfied in experimental SANDI applications.

The M3 experiments indicate how inclusion-like structures can modify this gray-matter scenario. For $R_{\mathrm c}=7\,\mu\mathrm m$ and $\kappa_{\mathrm n}=200\,\mu\mathrm m/\mathrm s$, the M0--GPA radius $\mathrm{RMSE}_R$ was approximately $1.1\%$ for the nuclear-only control and $8.0\%$ after adding 20 impermeable inclusions. With the same inclusion population, the $\mathrm{RMSE}_R$ was approximately $4.7\%$ at $\kappa_{\mathrm o}=20\,\mu\mathrm m/\mathrm s$ and $0.4\%$ at $200\,\mu\mathrm m/\mathrm s$. Mitochondria exemplify biological structures with multiple membrane barriers, but our aqueous inclusions do not model mitochondrial internal architecture or establish their water permeability. Accordingly, these estimates quantify possible effects of the idealized barriers, not errors attributable to a measured population of mitochondria.

A complementary application is cell-size estimation in lymph nodes and tumors using PGSE measurements with different diffusion times, motivated by CEXI-related studies \parencite{P43,P54}. For the M1 cells with $R_{\mathrm c}=3$--$5\,\mu\mathrm m$, $R_{\mathrm n}/R_{\mathrm c}=0.8$, and $D_{\mathrm c}=0.6\,\mu\mathrm m^2/\mathrm{ms}$, both M0--GPA and M0--Strang generally recovered the outer radius with $\mathrm{RMSE}_R$ below $5\%$ using P2 and joint $R,D$ fitting across the sampled nuclear permeabilities. M0--GPA was more accurate for some low-permeability nuclear conditions, whereas M0--Strang performed better in several more permeable cases. In M3, even the largest impermeable-inclusion population ($N=60$) produced radius $\mathrm{RMSE}_R$ values below $3\%$ for the $R_{\mathrm c}=5\,\mu\mathrm m$ cell examined with P2. These results support the potential usefulness of a homogeneous intracellular sphere for selected CEXI-like acquisitions. However, they do not validate the complete CEXI tissue model, which also includes extracellular water and transmembrane exchange.

Several assumptions delimit the biological interpretation of these results. We modeled isolated cells with spherical, impermeable outer boundaries and idealized nuclei and aqueous inclusions. The simulations omitted extracellular water, exchange across the plasma membrane, compartment-dependent relaxation, susceptibility effects, and distributions of cell and organelle shapes. In particular, we did not examine departures from a spherical external cell geometry. The distinct cellular parameters selected for P1 and P2 represent different illustrative applications rather than a matched comparison of acquisition protocols. Finally, the permeability and inclusion parameters explored here describe controlled physical scenarios, not measured organelle-specific properties. Our analysis was restricted to two PGSE acquisition settings. Other diffusion encodings may change sensitivity to intracellular structure; notably, previous simulations using oscillating-gradient spin echo (OGSE) found stronger contrast for changes in the nuclear-to-cell volume ratio than conventional PGSE under the conditions examined \parencite{P07,P27}. The goal of the present study was not to estimate nuclear dimensions, positions, or organelle permeabilities, but to determine their effects when conventional homogeneous-sphere models are used to estimate the outer cell radius. Future work combining experimentally informed intracellular geometries, other gradient waveforms, and models of complete tissue compartments could evaluate how these effects translate to real diffusion MRI data. More realistic tissue geometries could also be explored using Monte Carlo diffusion simulation and numerical substrate-generation frameworks developed for complex microstructures \parencite{RafaelPatino2020MCDC,VillarrealHaro2023CACTUS}.

\section{Conclusions}
Our results show that homogeneous-sphere diffusion MRI models can yield accurate estimates of the outer cell radius despite intracellular heterogeneity, but their reliability depends on internal membrane permeability, cellular dimensions, acquisition conditions, and fitting constraints. Nuclear displacement produced relatively small additional effects in the configurations examined, whereas nuclear and organelle membranes could introduce substantial radius errors. A more accurate homogeneous-sphere signal model did not always recover the radius more accurately under structural mismatch, and a closer signal fit did not guarantee a more accurate radius estimate. These findings support the conditional use of simple intracellular models for cell-radius estimation in SANDI- and CEXI-like applications, while emphasizing the importance of assessing their validity for the cellular structures and acquisitions of interest.

\section*{CRediT authorship contribution statement}
\textbf{Erick J. Canales-Rodríguez:} Conceptualization, Methodology, Software, Validation, Formal analysis, Investigation, Data curation, Resources, Visualization, Supervision, Project administration, Writing -- original draft, Writing -- review \& editing.
\textbf{Ekin Taskin:} Investigation, Writing -- review \& editing.
\textbf{Juan Manuel Górriz:} Investigation, Writing -- review \& editing.
\textbf{Jean-Philippe Thiran:} Investigation, Writing -- review \& editing.
\textbf{Jonathan Rafael-Patiño:} Conceptualization, Investigation, Writing -- review \& editing.

\section*{Acknowledgements and Funding}
E.J.C.-R. has received financial support through the ``Ramón y Cajal'' Excellence Fellowship program (Grant RYC2023-042763-I), funded by MICIU/AEI/\allowbreak10.13039/\allowbreak501100011033 and by the European Social Fund Plus (ESF+).

\section*{Declaration of competing interest}
The authors declare that they have no known competing financial interests or personal relationships that could have appeared to influence the work reported in this paper. Given his role as Associate Editor of \emph{NeuroImage}, Juan Manuel Górriz Sáez will have no involvement in the peer review of this manuscript and no access to information regarding its peer review. The editorial process must be handled independently of this author.

\section*{Data and code availability}
The source code, numerical datasets, and scripts used to reproduce the results and figures presented in this study are publicly available at \url{https://github.com/ejcanalesr/Intracellular-Structure-dMRI-Cell-Size-Estimation}.

\section*{Declaration of generative AI and AI-assisted technologies in the manuscript preparation process}
During the preparation of this manuscript, the authors used ChatGPT (OpenAI) to assist with manuscript organization, drafting, language editing, and improving clarity. The authors critically reviewed and revised the resulting text and take full responsibility for the manuscript's content.

\printbibliography

@article{P01,
  author = {Gregory S. Duane and Yanwei Wang and Blake R. Walters and Jae K. Kim},
  title = {{A pulse sequence optimization method for assessment of nucleus size in q-space analysis of idealized cells}},
  year = {2014},
  journal = {Journal of Magnetic Resonance},
  volume = {238},
  pages = {115-125},
  doi = {10.1016/j.jmr.2013.10.012},
  url = {https://doi.org/10.1016/j.jmr.2013.10.012},
}

@article{P07,
  author = {Junzhong Xu and Mark D. Does and John C. Gore},
  title = {{Sensitivity of MR diffusion measurements to variations in intracellular structure: Effects of nuclear size}},
  year = {2009},
  journal = {Magnetic Resonance in Medicine},
  volume = {61},
  number = {4},
  pages = {828-833},
  doi = {10.1002/mrm.21793},
  url = {https://doi.org/10.1002/mrm.21793},
}

@article{P08,
  author = {Junzhong Xu and Xiaoyu Jiang and Hua Li and Lori R. Arlinghaus and Eliot T. McKinley and Sean P. Devan and Benjamin M. Hardy and Jingping Xie and Hakmook Kang and A. Bapsi Chakravarthy and John C. Gore},
  title = {{Magnetic resonance imaging of mean cell size in human breast tumors}},
  year = {2020},
  journal = {Magnetic Resonance in Medicine},
  volume = {83},
  number = {6},
  pages = {2002-2014},
  doi = {10.1002/mrm.28056},
  url = {https://doi.org/10.1002/mrm.28056},
}

@article{P09,
  author = {Junzhong Xu and Xiaoyu Jiang and Sean P. Devan and Lori R. Arlinghaus and Eliot T. McKinley and Jingping Xie and Zhongliang Zu and Qing Wang and A. Bapsi Chakravarthy and Yong Wang and John C. Gore},
  title = {{MRI‐cytometry: Mapping nonparametric cell size distributions using diffusion MRI}},
  year = {2021},
  journal = {Magnetic Resonance in Medicine},
  volume = {85},
  number = {2},
  pages = {748-761},
  doi = {10.1002/mrm.28454},
  url = {https://doi.org/10.1002/mrm.28454},
}

@article{P14,
  author = {Xiaoyu Jiang and Sean P. Devan and Jingping Xie and John C. Gore and Junzhong Xu},
  title = {{Improving MR cell size imaging by inclusion of transcytolemmal water exchange}},
  year = {2022},
  journal = {NMR in Biomedicine},
  volume = {35},
  number = {12},
  pages = {e4799},
  doi = {10.1002/nbm.4799},
  url = {https://doi.org/10.1002/nbm.4799},
}

@article{P25,
  author = {Daniel C. Colvin and Jerome Jourquin and Junzhong Xu and Mark D. Does and Lourdes Estrada and John C. Gore},
  title = {{Effects of intracellular organelles on the apparent diffusion coefficient of water molecules in cultured human embryonic kidney cells}},
  year = {2011},
  journal = {Magnetic Resonance in Medicine},
  volume = {65},
  number = {3},
  pages = {796-801},
  doi = {10.1002/mrm.22666},
  url = {https://doi.org/10.1002/mrm.22666},
}

@article{P27,
  author = {Junzhong Xu and Mark D. Does and John C. Gore},
  title = {{Dependence of temporal diffusion spectra on microstructural properties of biological tissues}},
  year = {2011},
  journal = {Magnetic Resonance Imaging},
  volume = {29},
  number = {3},
  pages = {380-390},
  doi = {10.1016/j.mri.2010.10.002},
  url = {https://doi.org/10.1016/j.mri.2010.10.002},
}

@article{P31,
  author = {Xiaoyu Jiang and Hua Li and Jingping Xie and Ping Zhao and John C. Gore and Junzhong Xu},
  title = {{Quantification of cell size using temporal diffusion spectroscopy}},
  year = {2016},
  journal = {Magnetic Resonance in Medicine},
  volume = {75},
  number = {3},
  pages = {1076-1085},
  doi = {10.1002/mrm.25684},
  url = {https://doi.org/10.1002/mrm.25684},
}

@article{P34,
  author = {Xiaoyu Jiang and Hua Li and Jingping Xie and Eliot T. McKinley and Ping Zhao and John C. Gore and Junzhong Xu},
  title = {{In vivo imaging of cancer cell size and cellularity using temporal diffusion spectroscopy}},
  year = {2017},
  journal = {Magnetic Resonance in Medicine},
  volume = {78},
  number = {1},
  pages = {156-164},
  doi = {10.1002/mrm.26356},
  url = {https://doi.org/10.1002/mrm.26356},
}

@article{P37,
  author = {Nathan S. White and Anders M. Dale},
  title = {{Distinct effects of nuclear volume fraction and cell diameter on high b‐value diffusion MRI contrast in tumors}},
  year = {2014},
  journal = {Magnetic Resonance in Medicine},
  volume = {72},
  number = {5},
  pages = {1435-1443},
  doi = {10.1002/mrm.25039},
  url = {https://doi.org/10.1002/mrm.25039},
}

@article{P38,
  author = {Maryam Afzali and Markus Nilsson and Marco Palombo and Derek K Jones},
  title = {{SPHERIOUSLY? The challenges of estimating sphere radius non-invasively in the human brain from diffusion MRI}},
  year = {2021},
  journal = {NeuroImage},
  volume = {237},
  pages = {118183},
  doi = {10.1016/j.neuroimage.2021.118183},
  url = {https://doi.org/10.1016/j.neuroimage.2021.118183},
}

@article{P39,
  author = {Charlie Aird-Rossiter and Hui Zhang and Daniel C. Alexander and Derek K. Jones and Marco Palombo},
  title = {{Decoding gray matter, large-scale analysis of brain cell morphometry to inform microstructural modeling of diffusion MR signals}},
  year = {2026},
  journal = {Communications Biology},
  volume = {9},
  number = {1},
  pages = {138},
  doi = {10.1038/s42003-025-09353-5},
  url = {https://doi.org/10.1038/s42003-025-09353-5},
}

@article{P43,
  author = {Rémy Gardier and Juan Luis Villarreal Haro and Erick J. Canales‐Rodríguez and Ileana O. Jelescu and Gabriel Girard and Jonathan Rafael‐Patiño and Jean‐Philippe Thiran},
  title = {{Cellular Exchange Imaging (CEXI): Evaluation of a diffusion model including water exchange in cells using numerical phantoms of permeable spheres}},
  year = {2023},
  journal = {Magnetic Resonance in Medicine},
  volume = {90},
  number = {4},
  pages = {1625-1640},
  doi = {10.1002/mrm.29720},
  url = {https://doi.org/10.1002/mrm.29720},
}

@article{P44,
  author = {Denis S. Grebenkov},
  title = {{Pulsed-gradient spin-echo monitoring of restricted diffusion in multilayered structures}},
  year = {2010},
  journal = {Journal of Magnetic Resonance},
  volume = {205},
  number = {2},
  pages = {181-195},
  doi = {10.1016/j.jmr.2010.04.017},
}

@article{P46,
  author = {Jing‐Rebecca Li and Try Nguyen Tran and Van‐Dang Nguyen},
  title = {{Practical computation of the diffusion MRI signal of realistic neurons based on Laplace eigenfunctions}},
  year = {2020},
  journal = {NMR in Biomedicine},
  volume = {33},
  number = {10},
  pages = {e4353},
  doi = {10.1002/nbm.4353},
  url = {https://doi.org/10.1002/nbm.4353},
}

@article{P47,
  author = {Syver Døving Agdestein and Try Nguyen Tran and Jing‐Rebecca Li},
  title = {{Practical computation of the diffusion MRI signal based on Laplace eigenfunctions: permeable interfaces}},
  year = {2022},
  journal = {NMR in Biomedicine},
  volume = {35},
  number = {3},
  pages = {e4646},
  doi = {10.1002/nbm.4646},
  url = {https://doi.org/10.1002/nbm.4646},
}

@article{P48,
  author = {Hansol Lee and Kwok‐Shing Chan and Yixin Ma and Dongsuk Sung and Sohyun Han and DongKyu Lee and Eva A. Krijnen and Laleh Eskandarian and Aneri Bhatt and Julianna Gerold and HyungJoon Cho and Susie Y. Huang and Hong‐Hsi Lee},
  title = {{Clinical Soma and Neurite Density Imaging ( SANDI ): Translational Microstructure Mapping on Clinical 3T MRI Scanners}},
  year = {2026},
  journal = {Magnetic Resonance in Medicine},
  volume = {96},
  number = {6},
  pages = {2780-2794},
  doi = {10.1002/mrm.70563},
  url = {https://doi.org/10.1002/mrm.70563},
}

@misc{P54,
  author = {Ekin Taskin and Jonathan Rafael-Patiño and Erick Jorge Canales-Rodríguez and Jean-Philippe Thiran},
  title = {{Diffusion MRI protocol design for reliable parameter recovery: a unified framework across biophysical models}},
  year = {2026},
  journal = {arXiv preprint},
  pages = {2610.28099v1},
  doi = {10.48550/arXiv.2610.28099},
  url = {https://doi.org/10.48550/arXiv.2610.28099},
}

@article{P55,
  author       = {Si, Hang},
  title        = {{TetGen}, a Delaunay-Based Quality Tetrahedral Mesh Generator},
  journaltitle = {ACM Transactions on Mathematical Software},
  year         = {2015},
  volume       = {41},
  number       = {2},
  pages        = {11:1--11:36},
  doi          = {10.1145/2629697}
}

@article{E07,
  author = {Marco Palombo and Andrada Ianus and Michele Guerreri and Daniel Nunes and Daniel C. Alexander and Noam Shemesh and Hui Zhang},
  title = {{SANDI: A compartment-based model for non-invasive apparent soma and neurite imaging by diffusion MRI}},
  year = {2020},
  journal = {NeuroImage},
  volume = {215},
  pages = {116835},
  doi = {10.1016/j.neuroimage.2020.116835},
  url = {https://doi.org/10.1016/j.neuroimage.2020.116835},
}

@article{E09,
  author = {Jing-Rebecca Li and Van-Dang Nguyen and Try Nguyen Tran and Jan Valdman and Cong-Bang Trang and Khieu Van Nguyen and Duc Thach Son Vu and Hoang An Tran and Hoang Trong An Tran and Thi Minh Phuong Nguyen},
  title = {{SpinDoctor: A MATLAB toolbox for diffusion MRI simulation}},
  year = {2019},
  journal = {NeuroImage},
  volume = {202},
  pages = {116120},
  doi = {10.1016/j.neuroimage.2019.116120},
  url = {https://doi.org/10.1016/j.neuroimage.2019.116120},
}

@article{E15,
  author = {Gogulan Karunanithy and Richard J. Wheeler and Louise R. Tear and Nicola J. Farrer and Stephen Faulkner and Andrew J. Baldwin},
  title = {{INDIANA: An in-cell diffusion method to characterize the size, abundance and permeability of cells}},
  year = {2019},
  journal = {Journal of Magnetic Resonance},
  volume = {302},
  pages = {1-13},
  doi = {10.1016/j.jmr.2018.12.001},
  url = {https://doi.org/10.1016/j.jmr.2018.12.001},
}

@article{E16,
  author = {Weronika Mazur and Artur T. Krzyżak},
  title = {{Attempts at the Characterization of In-Cell Biophysical Processes Non-Invasively---Quantitative NMR Diffusometry of a Model Cellular System}},
  year = {2020},
  journal = {Cells},
  volume = {9},
  number = {9},
  pages = {2124},
  doi = {10.3390/cells9092124},
  url = {https://doi.org/10.3390/cells9092124},
}

@article{P56,
  author = {Eleftheria Panagiotaki and Simon Walker-Samuel and Bernard Siow and S. Peter Johnson and Vineeth Rajkumar and R. Barbara Pedley and Mark F. Lythgoe and Daniel C. Alexander},
  title = {{Noninvasive Quantification of Solid Tumor Microstructure Using VERDICT MRI}},
  year = {2014},
  journal = {Cancer Research},
  volume = {74},
  number = {7},
  pages = {1902--1912},
  doi = {10.1158/0008-5472.CAN-13-2511},
  url = {https://doi.org/10.1158/0008-5472.CAN-13-2511},
}

@article{P57,
  author = {Olivier Reynaud and Kerryanne Veronica Winters and Dung Minh Hoang and Youssef Zaim Wadghiri and Dmitry S. Novikov and Sungheon Gene Kim},
  title = {{Pulsed and oscillating gradient MRI for assessment of cell size and extracellular space (POMACE) in mouse gliomas}},
  year = {2016},
  journal = {NMR in Biomedicine},
  volume = {29},
  number = {10},
  pages = {1350--1363},
  doi = {10.1002/nbm.3577},
  url = {https://doi.org/10.1002/nbm.3577},
}

@article{Alexander2019Review,
  author = {Daniel C. Alexander and Tim B. Dyrby and Markus Nilsson and Hui Zhang},
  title = {Imaging brain microstructure with diffusion {MRI}: practicality and applications},
  journal = {NMR in Biomedicine},
  year = {2019},
  volume = {32},
  number = {4},
  pages = {e3841},
  doi = {10.1002/nbm.3841}
}

@article{Wen2017MCF7,
  author = {Yuhua Wen and Zhan Chen and Jianfen Lu and Elizabeth Ables and Jean-Luc Scemama and Li V. Yang and Jun Q. Lu and Xin-Hua Hu},
  title = {Quantitative analysis and comparison of {3D} morphology between viable and apoptotic {MCF-7} breast cancer cells and characterization of nuclear fragmentation},
  journal = {PLOS ONE},
  year = {2017},
  volume = {12},
  number = {9},
  pages = {e0184726},
  doi = {10.1371/journal.pone.0184726}
}

@article{Wang2026SomaticMito,
  author = {Lu Wang and Linlin Li and Jiazheng Liu and Zichen Wang and Jing Liu and Sheng Chang and Jingbin Yuan and Xi Chen and Qiwei Xie and Lijun Shen and Xianhua Wang and Gang Li and Heping Cheng and Hua Han},
  title = {Quantitative reconstruction of neuronal mitochondrial network in neurites and somata in rat hippocampus and prefrontal cortex},
  journal = {Frontiers in Physiology},
  year = {2026},
  volume = {17},
  pages = {1735677},
  doi = {10.3389/fphys.2026.1735677}
}

@article{Neuman1974,
  author = {Neuman, C. H.},
  title = {Spin echo of spins diffusing in a bounded medium},
  journaltitle = {The Journal of Chemical Physics},
  year = {1974},
  volume = {60},
  number = {11},
  pages = {4508--4511},
  doi = {10.1063/1.1680931}
}

@article{Balinov1993,
  author = {Balinov, Balin and Jönsson, Bengt and Linse, Per and Söderman, Olle},
  title = {The NMR Self-Diffusion Method Applied to Restricted Diffusion: Simulation of Echo Attenuation from Molecules in Spheres and between Planes},
  journaltitle = {Journal of Magnetic Resonance, Series A},
  year = {1993},
  volume = {104},
  number = {1},
  pages = {17--25},
  doi = {10.1006/jmra.1993.1184}
}

@article{Callaghan1997,
  author = {Callaghan, Paul T.},
  title = {A simple matrix formalism for spin echo analysis of restricted diffusion under generalized gradient waveforms},
  journal = {Journal of Magnetic Resonance},
  year = {1997}, volume = {129}, number = {1}, pages = {74--84},
  doi = {10.1006/jmre.1997.1233}
}

@article{Grebenkov2008,
  author = {Grebenkov, Denis S.},
  title = {Laplacian eigenfunctions in NMR. I. A numerical tool},
  journal = {Concepts in Magnetic Resonance Part A},
  year = {2008}, volume = {32A}, number = {4}, pages = {277--301},
  doi = {10.1002/cmr.a.20117}
}

@article{CanalesRodriguez2026CylSurface,
  author = {Canales-Rodríguez, Erick J. and Tax, Chantal M. W. and Górriz, Juan Manuel and Jones, Derek K. and Thiran, Jean-Philippe and Rafael-Patiño, Jonathan},
  title = {Exact analytical PGSE signal for diffusion confined to a cylindrical surface using a spectral Laplacian formalism},
  journal = {Physics in Medicine \& Biology},
  year = {2026}, volume = {71}, number = {21}, pages = {215006},
  doi = {10.1088/1361-6560/aeb2a0}
}

@article{CoddCallaghan1999,
  author = {Codd, Sarah L. and Callaghan, Paul T.},
  title = {Spin echo analysis of restricted diffusion under generalized gradient waveforms: Planar, cylindrical, and spherical pores with wall relaxivity},
  journal = {Journal of Magnetic Resonance},
  year = {1999},
  volume = {137},
  number = {2},
  pages = {358--372},
  doi = {10.1006/jmre.1998.1679}
}

@article{Grebenkov2009,
  author = {Grebenkov, Denis S.},
  title = {Laplacian eigenfunctions in NMR. II. Theoretical advances},
  journal = {Concepts in Magnetic Resonance Part A},
  year = {2009},
  volume = {34A},
  number = {5},
  pages = {264--296},
  doi = {10.1002/cmr.a.20145}
}

@article{Jelescu2022NEXI,
  author = {Ileana O. Jelescu and Alexandre de Skowronski and Françoise Geffroy and Marco Palombo and Dmitry S. Novikov},
  title = {{Neurite Exchange Imaging (NEXI): A minimal model of diffusion in gray matter with inter-compartment water exchange}},
  journal = {NeuroImage},
  volume = {256},
  pages = {119277},
  year = {2022},
  doi = {10.1016/j.neuroimage.2022.119277},
  url = {https://doi.org/10.1016/j.neuroimage.2022.119277},
}

@article{Virtanen2020SciPy,
  author = {Virtanen, Pauli and Gommers, Ralf and Oliphant, Travis E. and Haberland, Matt and Reddy, Tyler and Cournapeau, David and Burovski, Evgeni and Peterson, Pearu and Weckesser, Warren and Bright, Jonathan and van der Walt, St{\'e}fan J. and Brett, Matthew and Wilson, Joshua and Millman, K. Jarrod and Mayorov, Nikolay and Nelson, Andrew R. J. and Jones, Eric and Kern, Robert and Larson, Eric and Carey, C. J. and Polat, {\.I}lhan and Feng, Yu and Moore, Eric W. and VanderPlas, Jake and Laxalde, Denis and Perktold, Josef and Cimrman, Robert and Henriksen, Ian and Quintero, E. A. and Harris, Charles R. and Archibald, Anne M. and Ribeiro, Ant{\^o}nio H. and Pedregosa, Fabian and van Mulbregt, Paul},
  title = {{SciPy 1.0: Fundamental Algorithms for Scientific Computing in Python}},
  journal = {Nature Methods},
  year = {2020},
  volume = {17},
  pages = {261--272},
  doi = {10.1038/s41592-019-0686-2},
}

@article{Eden2003Powder,
  author = {Edén, Mattias},
  title = {Computer simulations in solid-state NMR. III. Powder averaging},
  journaltitle = {Concepts in Magnetic Resonance Part A},
  year = {2003},
  volume = {18A},
  number = {1},
  pages = {24--55},
  doi = {10.1002/cmr.a.10065}
}

@article{Kaden2016SphericalMean,
  author = {Kaden, Enrico and Kruggel, Frithjof and Alexander, Daniel C.},
  title = {Quantitative mapping of the per-axon diffusion coefficients in brain white matter},
  journaltitle = {Magnetic Resonance in Medicine},
  year = {2016},
  volume = {75},
  number = {4},
  pages = {1752--1763},
  doi = {10.1002/mrm.25734}
}

@article{Barakovic2023AxonRadius,
  author = {Barakovic, Muhamed and Pizzolato, Marco and Tax, Chantal M. W. and Rudrapatna, Umesh and Magon, Stefano and Dyrby, Tim B. and Granziera, Cristina and Thiran, Jean-Philippe and Jones, Derek K. and Canales-Rodríguez, Erick J.},
  title = {Estimating axon radius using diffusion-relaxation {MRI}: calibrating a surface-based relaxation model with histology},
  journaltitle = {Frontiers in Neuroscience},
  year = {2023},
  volume = {17},
  pages = {1209521},
  doi = {10.3389/fnins.2023.1209521}
}

@article{Schiavi2023ClinicalSANDI,
  author = {Schiavi, Simona and Palombo, Marco and Zacà, Domenico and Tazza, Francesco and Lapucci, Caterina and Castellan, Lucio and Costagli, Mauro and Inglese, Matilde},
  title = {Mapping tissue microstructure across the human brain on a clinical scanner with soma and neurite density image metrics},
  journaltitle = {Human Brain Mapping},
  year = {2023},
  doi = {10.1002/hbm.26416},
  url = {https://doi.org/10.1002/hbm.26416},
}

@article{Olesen2022GrayMatter,
  author = {Olesen, Jonas L. and Østergaard, Leif and Shemesh, Noam and Jespersen, Sune N.},
  title = {Diffusion time dependence, power-law scaling, and exchange in gray matter},
  journaltitle = {NeuroImage},
  year = {2022},
  volume = {251},
  pages = {118976},
  doi = {10.1016/j.neuroimage.2022.118976},
  url = {https://doi.org/10.1016/j.neuroimage.2022.118976},
}

@article{RafaelPatino2020MCDC,
  author = {Rafael-Patiño, Jonathan and Romascano, David and Ramirez-Manzanares, Alonso and Canales-Rodríguez, Erick J. and Girard, Gabriel and Thiran, Jean-Philippe},
  title = {Robust Monte-Carlo Simulations in Diffusion-MRI: Effect of the Substrate Complexity and Parameter Choice on the Reproducibility of Results},
  journaltitle = {Frontiers in Neuroinformatics},
  year = {2020},
  volume = {14},
  pages = {8},
  doi = {10.3389/fninf.2020.00008},
  url = {https://doi.org/10.3389/fninf.2020.00008},
}

@article{VillarrealHaro2023CACTUS,
  author = {Villarreal-Haro, Juan Luis and Gardier, Rémy and Canales-Rodríguez, Erick J. and Fischi-Gomez, Elda and Girard, Gabriel and Thiran, Jean-Philippe and Rafael-Patiño, Jonathan},
  title = {CACTUS: a computational framework for generating realistic white matter microstructure substrates},
  journaltitle = {Frontiers in Neuroinformatics},
  year = {2023},
  volume = {17},
  pages = {1208073},
  doi = {10.3389/fninf.2023.1208073},
  url = {https://doi.org/10.3389/fninf.2023.1208073},
}
\end{document}